\documentclass[11pt,a4paper]{article}

\usepackage[margin=27mm,top=25mm,bottom=26mm,headheight=14pt]{geometry}
\usepackage[T1]{fontenc}
\usepackage[utf8]{inputenc}
\usepackage{newtxtext}
\usepackage{amsmath,mathtools}
\usepackage{amsthm}
\usepackage{newtxmath}
\usepackage{mathrsfs}
\usepackage{microtype,booktabs,array,graphicx,pgfplots,caption,fancyhdr,enumitem}
\usepackage[numbers,sort&compress]{natbib}
\usepackage[hidelinks]{hyperref}
\pgfplotsset{compat=1.18}
\hypersetup{pdfauthor={Kiseop Lee},pdftitle={From statistical risk to trading regret under transaction costs},pdfsubject={Reset-compatible and stationary correctors; finite-horizon regret certificates}}
\fancypagestyle{plain}{\fancyhf{}\fancyfoot[C]{\thepage}}
\theoremstyle{plain}
\newtheorem{theorem}{Theorem}[section]
\newtheorem{proposition}[theorem]{Proposition}

\newtheorem{corollary}[theorem]{Corollary}
\theoremstyle{definition}
\newtheorem{assumption}[theorem]{Assumption}

\theoremstyle{remark}
\newtheorem{remark}[theorem]{Remark}
\DeclareMathOperator{\sgn}{sgn}\DeclareMathOperator{\Proj}{Proj}
\DeclareMathOperator{\tr}{tr}\DeclareMathOperator{\TV}{TV}

\newcommand{\E}{\mathbb E}\newcommand{\Pp}{\mathbb P}
\newcommand{\R}{\mathbb R}\newcommand{\F}{\mathcal F}
\newcommand{\dd}{\,\mathrm d}\newcommand{\ind}{\mathbf1}
\newcommand{\lo}{\underline\theta}\newcommand{\hi}{\overline\theta}
\newcommand{\Wgt}{\mathcal W}\newcommand{\Loss}{\Lambda}
\newcommand{\Znorm}{\mathcal Z}\newcommand{\Gap}{G}
\newcommand{\Value}{\mathsf F}\newcommand{\Reg}{\operatorname{Reg}}
\newcommand{\Cert}{\mathscr B}
\newcommand{\Defect}{\mathscr D}

\begin{document}
\thispagestyle{plain}
\begin{center}
{\Large\bfseries From statistical risk to trading regret\\[3pt]
under transaction costs\par}
\vspace{8pt}
{\large Kiseop Lee\par}
\vspace{2pt}
{\small Department of Statistics, Purdue University\par}
\today
\end{center}
\begin{abstract}
We study the cost of information asymmetry between two traders in a mean-reverting market with transaction costs. The informed trader knows the true model parameter, whereas the uninformed trader estimates it sequentially from the observed price process. We measure the economic cost of this informational difference by trading regret, defined as the uninformed trader's expected net-profit shortfall from the informed finite-horizon optimum. We derive a risk-to-regret relation using policy-specific Poisson correctors that account for inventory resets when trading bands change. Stationarity of the corrector at the informed optimum permits fixed-interval parameter updates and yields logarithmic regret with an explicit leading constant. For symmetric mean-reverting diffusions, an exact deficit identity gives a finite-horizon certificate for the informed value. Sign-drift and Ornstein--Uhlenbeck models provide explicit examples, with local time yielding a particularly simple estimator in the sign-drift case.
\end{abstract}




\section{Introduction}\label{sec:intro}
We study a market with two traders who have different levels of information about the dynamics of a mean-reverting asset. The informed trader knows the true parameter $\theta$ from time zero, while the uninformed trader estimates it sequentially from the observed price process. Both traders face the same transaction costs and position constraints, and neither knows future price shocks. Thus, the information asymmetry concerns knowledge of the model parameter rather than future price information, and it diminishes as the uninformed trader learns from observations. We measure the economic cost of this information asymmetry through the difference in their expected trading performance.
Write $\Pi_U(H)$ for profit after all transaction costs, including entry and liquidation, and let $\mathcal A_U$ be the common class of admissible nonanticipative strategies. The informed value is
\begin{equation}\label{eq:full-value}
\Value_\theta(U):=\sup_{H\in\mathcal A_U}\E_\theta[\Pi_U(H)].
\end{equation}
For an uninformed trader's strategy $\widehat H\in\mathcal A_U$, its \emph{trading regret} is
\begin{equation}\label{eq:genuine-regret}
\boxed{\Reg_\theta(U;\widehat H)
:=\Value_\theta(U)-\E_\theta[\Pi_U(\widehat H)]\ge0.}
\end{equation}
Regret is forgone expected profit, not realized loss, variance, or drawdown. Expectations are taken at a fixed true parameter $\theta$. We omit $\widehat H$ from the notation when the learning rule is fixed.

We define the estimation risk,
\begin{equation}\label{eq:estimation-risk}
r_\theta(u):=\E_\theta\|\widehat\theta(u)-\theta\|^2,
\end{equation}
which measures parameter error.

To connect this statistical risk to trading regret, we introduce
the informed long-run net-profit rate $R_\theta^*$, obtained when
the true parameter is known and the corresponding fixed policy is
used.
The uninformed trader is first compared with the benchmark
$UR_\theta^*$. This rate benchmark provides a tractable intermediate
comparison between parameter estimation and trading performance. It is not, however, the informed
finite-horizon value $F_\theta(U)$ appearing in the definition of
trading regret. We therefore show separately that
\[
F_\theta(U)-UR_\theta^*=O(1).
\]
This bounded finite-horizon correction transfers the long-run rate
comparison to the trading regret in~\eqref{eq:genuine-regret}.


To control the long-run rate comparison, a policy-specific Poisson corrector keeps track of the missing inventory value. We extend it beyond the policy's continuation region by valuing an immediate reset net of its cost. Under a minimal-reset rule---retain the position whenever the new band allows it---neighboring endpoint terms cancel. The remaining correction depends on changes in estimates, rather than on the number of updates.

For the diffusion bands considered here, the corrector is stationary at the informed optimum. This stationarity makes the correction second order in the estimation errors. This second-order bound permits fixed-interval parameter updates. In the sign-drift and Ornstein--Uhlenbeck models it yields logarithmic regret with coefficient $\kappa_\theta=\tfrac12\operatorname{tr}(A_\theta\Sigma_\theta)$, where $A_\theta$ is policy-loss curvature and $\Sigma_\theta$ is estimator asymptotic covariance. The observation and boundary-execution rules remain continuous.

The same construction verifies the informed benchmark over all capped, integrable finite-variation holdings. An exact decomposition into nonnegative running and trading deficits places the informed value in a computable interval of width at most $3c$, where $c$ is the cost per unit inventory change. The comparison thus extends beyond fixed bands, without solving a finite-horizon free-boundary problem.

\subsection{Related work}
Cao, \v{S}i\v{s}ka, Szpruch and Treetanthiploet~\cite{cao2026} give the closest financial learning comparison. They bound an ergodic market-making performance gap by integrated squared parameter error plus a horizon-independent term; their estimator yields a $(\log T)^2$ bound. In this study, we consider transaction costs and changing continuation regions under passive observations, and compare the uninformed trader with the finite-horizon informed optimum.

For adaptive Poisson decompositions, Andrieu and Moulines~\cite{andrieu2006} control differences of neighboring Poisson solutions by adaptation increments. Car\`e et al.~\cite{care2026} establish weighted Lipschitz regularity. We use this first-order mechanism after incorporating the reset cost. The fixed-refresh result needs more: stationarity of the normalized corrector at the informed band.

Threshold trading under linear costs and a position cap is studied by de Lataillade et al.~\cite{delataillade2012}, and mean-reverting no-trade buffers by Martin and Sch\"oneborn~\cite{martin2011}. The switching--singular-control connection of Guo and Tomecek~\cite{guo2008} and the smooth-fit analysis of Pham~\cite{pham2007} underlie our finite-variation verification. Here an explicit deficit identity provides the $3c$ certificate needed for the learning comparison.

Other continuous-time learning problems include episodic LQ control~\cite{basei2022}, impulse control~\cite{christensen2023}, and Brownian steering~\cite{ankirchner2024}. In those settings actions change the observed state. Our statistical examples instead use classical threshold-diffusion inference~\cite{lejay2020} and an OU occupation average. Local-time pricing and hedging~\cite{cox2008} provide a different financial use of local time; discrete threshold-diffusion inference is treated in~\cite{mazzonetto2024}.

The contribution is the cost-compatible moving-boundary construction, its second-order stability, and the resulting fixed-refresh regret constants and finite-horizon certificate. The leading constants are specific to the stated learning policies.

Sections~\ref{sec:abstract} and~\ref{sec:stable} develop the transfer results. Section~\ref{sec:diffusions} verifies them for diffusion trading bands; Section~\ref{sec:examples} treats the statistical examples, and section ~\ref{sec:clock} returns to calendar time through the variance clock. Numerical experiments follow in Section~\ref{sec:numerics}.

\section{Performance criteria and the basic transfer}\label{sec:abstract}
\subsection{Policies and trading costs}
Fix a finite trading horizon $U>0$. Let $Y$ be an exogenous
Markov process with state space $E$, defined under $\Pp_\theta$
and observed in a filtration $(\mathcal F_u)_{0\le u\le U}$
satisfying the usual conditions. The true model parameter $\theta$ belongs to a compact set
$\Theta\subset\mathbb R^d$, for some fixed $d\ge1$.
The law of $Y$ is unaffected by trading.

We use $\eta\in\Theta$ as a candidate parameter value for selecting
a policy. The true parameter $\theta$ determines the law of the
observed process, whereas $\eta$ determines the policy being used.
Thus $\eta=\theta$ for the informed policy, while an uninformed
trader later uses an estimate $\eta=\widehat\theta$.

A policy is a trading rule that determines the position process:
it specifies when the current inventory position is retained and
when it is changed as the observed state evolves. We denote by
$H^\eta$ the position process generated by the policy indexed by
$\eta$.

We write $Q$ for the finite set of possible inventory positions
and $D_\eta\subseteq E\times Q$ for the continuation region of
policy $\eta$, namely the set of states in which the current
position is retained. Leaving this region triggers a
policy-prescribed position change and the corresponding
transaction cost. In the diffusion trading
model of Section~4, $E=\mathbb R$ and $Q=\{-1,+1\}$.

By a frozen policy we mean that the policy index \(\eta\), and hence the trading rule, is held fixed; the position \(H^\eta\) may still change within the interval as prescribed by that rule. For a policy index $\eta$ held fixed on $[a,b]$, let
$J_{a,b}^{\eta}$ denote its \emph{frozen-policy P\&L}. This is the
trading gain earned on $[a,b]$, net of transaction costs generated
internally by the policy while $\eta$ is kept fixed. It does not
include the cost of entering or resetting into the policy at $a$, nor
the cost of resetting or liquidating the position at $b$.

For the trading model considered below, if $H^\eta$ denotes the
position generated by the frozen policy, then
\[
J_{a,b}^{\eta}
=
\int_a^b H_{u-}^{\eta}\,\dd Y_u
-
c\,\TV^{\rm int}_{[a,b]}(H^\eta),
\]
where $\TV^{\rm int}_{[a,b]}(H^\eta)$ denotes the
\emph{internal total variation}, recording only position changes
prescribed by the policy while $\eta$ remains fixed.
Thus a reversal triggered by reaching a trading boundary is included
in $\TV^{\rm int}_{[a,b]}(H^\eta)$, whereas an entry, reset, or
liquidation caused by beginning or ending the frozen-policy block
is not.

When frozen policies are concatenated, their $J$-terms account for
the gains and internal trading costs within the individual blocks.
The costs of initial entry, resets between blocks, and terminal
liquidation are accounted for separately. Combining all these terms
gives the total net profit
\begin{equation}\label{eq:pnl}
\Pi_U(H)
=
\int_0^U H_{u-}\,\dd Y_u
-
c\,\TV_U(H),
\end{equation}
where $\TV_U(H)$ includes every position change, including initial
entry, internal reversals, policy resets, and terminal liquidation.
Here $H^\eta$ denotes the position process generated by a single
frozen policy $\eta$, whereas $H$ denotes a general whole-horizon
trading strategy, which may concatenate policies with different
indices. Thus $H=H^\eta$ when a single policy is used throughout the horizon,
but the adaptive strategies considered below are generally not of
this form.
A unit-position reversal therefore costs $2c$. The fee is per
inventory unit rather than proportional to market value. 

In the finite-mode notation used below, we write
\[
k(y,q,q'):=c|q'-q|
\]
for the transaction cost of changing the position from $q$ to $q'$, with the
state argument retained for the more general notation used later.

The distinction between $J_{a,b}^{\eta}$ and $\Pi_U(H)$ is useful
because the policy parameter will change over time. The
Poisson-corrector identity is applied separately on intervals over
which the policy is frozen, and hence naturally applies to
$J_{a,b}^{\eta}$. The total profit $\Pi_U(H)$ is obtained only after
the frozen-policy blocks and the costs associated with changing
policies have been combined.

The policy family used below may have a finite mode set $Q$, while
the informed comparator class may be larger. We take $\mathcal A_U$ to be the class of adapted c\`adl\`ag holdings
in $[-1,1]$ with finite variation on $[0,U]$ and
$\E_\theta\TV_U(H)<\infty$. Initial inventory is zero and terminal
liquidation is compulsory. The informed rule may depend on $\theta$,
whereas the uninformed strategy is one observable, parameter-free
prescription for all $\theta\in\Theta$. Since the informed trader can
use the same prescription, the trading regret in
\eqref{eq:genuine-regret} is nonnegative.

In the general finite-mode formulation, the comparator class is
understood to contain the uninformed strategy as well. The supremum
in \eqref{eq:full-value} is outside the expectation, so the informed
benchmark is not a hindsight optimum. Trading regret includes the
initial observation period and any inefficiency due to the chosen
policy family or update rule.

\subsection{Rates, risk, and regret}

We first measure the performance of a policy when it is held fixed.
For a policy index $\eta$, define its long-run net-profit rate under
the true parameter $\theta$ by
\[
R_\theta(\eta)
:=
\lim_{T\to\infty}
\frac{1}{T}\E_\theta[J_{0,T}^{\eta}],
\]
whenever the limit exists and is independent of the admissible initial
state. Thus $R_\theta(\eta)$ is the expected net profit per unit time
obtained by operating policy $\eta$ indefinitely when the true model
parameter is $\theta$. We assume below that this rate is well defined
and that the corresponding finite-horizon P\&L admits a
Poisson-corrector decomposition. These properties are verified for
the trading bands in Section~\ref{sec:diffusions}.

The two arguments in $R_\theta(\eta)$ have different roles. The first,
$\theta$, determines the law of the observed process, whereas the
second, $\eta$, determines the policy being used. In particular,
$R_\theta(\eta)$ evaluates a policy selected using $\eta$ when the
true parameter is $\theta$.

The policy indexed by the true parameter is assumed to be optimal
within the fixed-policy family. We write
\begin{equation}\label{eq:loss-definition}
R_\theta^*:=R_\theta(\theta),\qquad
\Loss_\theta(\eta)
:=
R_\theta^*-R_\theta(\eta)\ge0.
\end{equation}
The statistical link enters through the estimation risk \(r_\theta(u)\) from \eqref{eq:estimation-risk}: under the quadratic-loss condition imposed below, expected policy loss is controlled by mean-square parameter error.
Here $R_\theta^*$ is the long-run net-profit rate of the informed
fixed policy: the true parameter $\theta$ determines both the law
of the observed process and the policy being used. By contrast,
$R_\theta(\eta)$ evaluates, under the same true law $\Pp_\theta$,
the policy selected using the candidate parameter value $\eta$.
Thus
$\Lambda_\theta(\eta)$
is the expected net profit per unit time forgone because the policy
is selected using $\eta$ rather than the true parameter $\theta$.
The inequality $\Lambda_\theta(\eta)\ge0$ follows from the assumed
optimality of the policy indexed by $\theta$ within the fixed-policy
family. In particular, $\Lambda_\theta(\theta)=0$. Later, $R_\theta(h;c)$ denotes the
rate of a band of width $h$, whereas $R_\theta(\eta)$ denotes the rate
of the band selected by the parameter value $\eta$.

The uninformed trader does not keep a single policy fixed. As the
estimate of $\theta$ changes, so does the policy. To compare the
resulting cumulative profit with the informed long-run rate, define
the signed \emph{long-run benchmark gap}
\begin{equation}\label{eq:long-run-gap}
\Gap_\theta(U)
:=
UR_\theta^*
-
\E_\theta[\Pi_U(\widehat H)].
\end{equation}
Unlike trading regret, $\Gap_\theta(U)$ need not be nonnegative.
The quantity $UR_\theta^*$ is an asymptotic rate benchmark and is not,
in general, the informed finite-horizon value.

Recall from \eqref{eq:full-value} that the informed finite-horizon
value is
\[
\Value_\theta(U)
=
\sup_{H\in\mathcal A_U}\E_\theta[\Pi_U(H)].
\]
The trading regret defined in \eqref{eq:genuine-regret} therefore
satisfies the exact identity
\begin{equation}\label{eq:regret-gap-identity}
\Reg_\theta(U)
=
\Gap_\theta(U)
+
\bigl[\Value_\theta(U)-UR_\theta^*\bigr].
\end{equation}

\begin{remark}
The distinction between \(G_\theta(U)\) and \(\operatorname{Reg}_\theta(U)\) is substantive. The long-run benchmark gap \(G_\theta(U)\) compares the uninformed trader with the linear benchmark \(UR_\theta^*\), obtained from the optimal informed stationary rate. This benchmark is analytically convenient because the loss from using an estimated policy can be expressed directly through the rate loss

$$
\Lambda_\theta(\eta)=R_\theta^*-R_\theta(\eta).
$$

However, \(UR_\theta^*\) is not itself a finite-horizon trading value. In particular, \(G_\theta(U)\) may be negative: over a finite horizon, a strategy may have expected profit exceeding the long-run rate benchmark without outperforming the informed finite-horizon optimum.

By contrast, \(\operatorname{Reg}_\theta(U)\) compares the uninformed trader with the informed value \(F_\theta(U)\), where both traders are evaluated over the same horizon and under the same admissibility and transaction-cost conventions. It is therefore nonnegative by construction and is the economically relevant measure of the cost of not knowing \(\theta\).

Identity \eqref{eq:regret-gap-identity} separates these two roles:

$$
\operatorname{Reg}_\theta(U)-G_\theta(U)
=
F_\theta(U)-UR_\theta^*.
$$

Thus a long-run rate comparison becomes a finite-horizon regret statement precisely when the informed finite-horizon correction on the right is controlled. Once this finite-horizon correction is uniformly \(O(1)\), as required below,
\(\operatorname{Reg}_\theta(U)=G_\theta(U)+O(1)\).
Consequently, the two quantities have the same leading asymptotics whenever these dominate \(O(1)\), including the same logarithmic leading constant.

\end{remark}

For reference, the main performance quantities are summarized below.
\begin{center}
\small
\renewcommand{\arraystretch}{1.17}
\begin{tabular}{@{}p{.23\linewidth}p{.71\linewidth}@{}}
\toprule
Symbol & Meaning and unit \\
\midrule
$r_\theta(u)$
&
Estimation risk: mean-square parameter error at observation time $u$.
\\
$\Loss_\theta(\eta)$
&
Policy loss rate: long-run net profit per unit time forgone by using
policy $\eta$ instead of the informed fixed policy.
\\
$\Gap_\theta(U)$
&
Long-run benchmark gap: cumulative expected profit difference from
$UR_\theta^*$; possibly signed.
\\
$\Reg_\theta(U)$
&
Trading regret: cumulative expected profit difference from the
informed finite-horizon value $\Value_\theta(U)$; nonnegative.
\\
\bottomrule
\end{tabular}
\end{center}

All performance comparisons below are differences of expectations,
rather than expected absolute pathwise differences.

\subsection{Assumptions}

The following assumption is the abstract form of the
Poisson-corrector decomposition used throughout the paper.
For a fixed policy, a solution of the associated Poisson equation
separates finite-horizon P\&L into its long-run rate, an endpoint
correction, and a martingale term. We state the resulting identity
as an assumption here and verify it for the diffusion trading
policies in Section~4.

\begin{assumption}[Frozen-policy identity]\label{ass:frozen}
There are jointly measurable correctors $V_{\theta,\eta}$ on $\mathcal D_\eta$ such that
\begin{equation}\label{eq:frozen}
J_{a,b}^{\eta}=(b-a)R_\theta(\eta)
 +V_{\theta,\eta}(Y_a,q_a)-V_{\theta,\eta}(Y_b,q_b)
 +M_{a,b}^{\eta}.
\end{equation}
The identity holds also when $\eta$ and the admissible starting mode are $\F_a$-measurable, with $\E_\theta[M_{a,b}^{\eta}\mid\F_a]=0$. All terms are integrable. There exist $A,M_2<\infty$ and a measurable weight $\Wgt\ge1$ such that
\begin{equation}\label{eq:weight}
|V_{\theta,\eta}(y,q)|\le A\Wgt(y),\qquad
\sup_{\theta\in\Theta}\sup_{u\ge0}\E_\theta\Wgt(Y_u)^2\le M_2.
\end{equation}
The moment bound is for the specified initial law of the observed process. It need not hold conditionally after selecting a policy.
\end{assumption}

\begin{assumption}[Quadratic policy loss and cost bounds]\label{ass:loss}
For finite constants $L,\overline R$ independent of $\theta,\eta$,
\begin{equation}\label{eq:quadratic}
0\le\Loss_\theta(\eta)\le L\|\eta-\theta\|^2,
\qquad |R_\theta^*|\le\overline R.
\end{equation}
We also impose the following exterior-cost bounds needed for the basic transfer.
Initial entry and terminal liquidation have uniformly bounded expected costs.
In addition, the expected reset cost at each update is uniformly bounded.
\end{assumption}

\begin{assumption}[Finite-horizon informed benchmark]\label{ass:benchmark}
The learning policy belongs to the comparator class $\mathcal A_U$, the value $\Value_\theta(U)$ in~\eqref{eq:full-value} is finite, and there is $C_F<\infty$ such that
\begin{equation}\label{eq:benchmark-bridge}
\sup_{\theta\in\Theta}\sup_{U\ge0}
\bigl|\Value_\theta(U)-UR_\theta^*\bigr|\le C_F.
\end{equation}
\end{assumption}
Assumption~\ref{ass:benchmark} is required for regret statements; without it the transfer controls only $\Gap_\theta$. Theorem~\ref{thm:global} verifies it for the full capped finite-variation class in the diffusion model.

For a diffusion with generator $\mathcal A_\theta$ and expected gain rate $g_\theta(y,q)$, a standard route to~\eqref{eq:frozen} is the Poisson equation with switch matching:
\begin{align}
\mathcal A_\theta V_{\theta,\eta}(y,q)+g_\theta(y,q)&=R_\theta(\eta)
 &&\text{in the continuation region},\label{eq:poisson-general}\\
V_{\theta,\eta}(y,q')-V_{\theta,\eta}(y,q)&=k(y,q,q')
 &&\text{at a prescribed internal switch}.\label{eq:matching-general}
\end{align}
Generalized It\^o's formula gives~\eqref{eq:frozen} once derivative matching, martingale integrability, and integrability of internal trading costs have been checked. Section~\ref{sec:diffusions} carries out these checks.

For~\eqref{eq:quadratic}, suppose the decision $a^*(\eta)$ is Lipschitz, $\mathscr R_\theta(a)$ has uniformly bounded second derivatives near those decisions, and $\nabla_a\mathscr R_\theta(a^*(\theta))=0$. Taylor's theorem then gives quadratic loss. The vanishing first derivative is essential when the optimum is constrained.

\subsection{Epoch policies and the basic transfer}
Choose deterministic epochs
\[
0<u_0<u_1<\cdots\uparrow\infty.
\]
Remain flat before $u_0$. At each epoch $u_k$, form an
$\mathcal F_{u_k}$-measurable estimate $\widehat\theta_k\in\Theta$,
select the policy indexed by $\widehat\theta_k$, and keep that policy
fixed until the next epoch or the terminal horizon $U$, whichever
comes first.

For $U>u_0$, put
\[
K=\#\{k:u_k<U\},\qquad
v_k=\min(u_{k+1},U),\qquad
\ell_k=v_k-u_k,\qquad
r_k=\E_\theta\|\widehat\theta_k-\theta\|^2.
\]
Here $v_k$ is the actual endpoint of the $k$th trading block:
it equals $u_{k+1}$ for a complete block and $U$ for the final
block when the horizon falls between two update epochs.
Thus $\ell_k$ is the actual block length and
$\sum_{k<K}\ell_k=U-u_0$.
At $u_k$, end the old block with its pre-reset inventory in the closure of its continuation domain, then apply the new reset once. This convention avoids double-charging a coincident boundary switch. At $U$, liquidate without a new parameter update.

\begin{theorem}[Basic transfer and its regret consequence]\label{thm:basic}
Under Assumptions~\ref{ass:frozen} and~\ref{ass:loss}, there are constants $C_0,C_1$, independent of $U$ and $\theta$, such that
\begin{equation}\label{eq:basic-transfer}
|\Gap_\theta(U)|
\le \overline R\min(U,u_0)+C_0+C_1K
 +L\sum_{k<K}\ell_k r_k.
\end{equation}
For $U\le u_0$ the sum and $K$ are zero. No independence between an estimate and its block-entry state is required. If Assumption~\ref{ass:benchmark} also holds, then
\begin{equation}\label{eq:basic-regret}
0\le\Reg_\theta(U)\le
C_F+\overline R\min(U,u_0)+C_0+C_1K+L\sum_{k<K}\ell_k r_k.
\end{equation}
\end{theorem}

\begin{proof}
We first consider $U>u_0$. For each block
$[u_k,v_k]$, write
\[
B_k
:=
V_{\theta,\widehat\theta_k}(Y_{u_k},q_{u_k})
-
V_{\theta,\widehat\theta_k}(Y_{v_k},q_{v_k})
\]
for its corrector endpoint term. Since
$\widehat\theta_k$ and the starting mode are
$\F_{u_k}$-measurable, the frozen-policy identity
\eqref{eq:frozen} gives
\[
J_{u_k,v_k}^{\widehat\theta_k}
=
\ell_k R_\theta(\widehat\theta_k)
+
B_k
+
M_k,
\qquad
\E_\theta[M_k\mid\F_{u_k}]=0.
\]
Taking expectations therefore yields
\[
\E_\theta
J_{u_k,v_k}^{\widehat\theta_k}
=
\ell_k
\E_\theta R_\theta(\widehat\theta_k)
+
\E_\theta B_k.
\]

Let $C_U^{\rm ext}$ denote the total cost of initial entry,
inter-block resets, and terminal liquidation. By the bookkeeping
convention of Section~2.1,
\[
\Pi_U
=
\sum_{k<K}
J_{u_k,v_k}^{\widehat\theta_k}
-
C_U^{\rm ext}.
\]
Hence
\begin{align*}
\Gap_\theta(U)
&=
UR_\theta^*
-
\E_\theta[\Pi_U]
\\
&=
UR_\theta^*
-
\sum_{k<K}
\ell_k\E_\theta R_\theta(\widehat\theta_k)
-
\sum_{k<K}\E_\theta B_k
+
\E_\theta C_U^{\rm ext}.
\end{align*}
Since
\[
\sum_{k<K}\ell_k=U-u_0,
\]
and
\[
R_\theta^*-R_\theta(\widehat\theta_k)
=
\Loss_\theta(\widehat\theta_k),
\]
we obtain the exact decomposition
\begin{equation}\label{eq:basic-gap-proof}
\Gap_\theta(U)
=
u_0R_\theta^*
+
\sum_{k<K}
\ell_k
\E_\theta\Loss_\theta(\widehat\theta_k)
-
\sum_{k<K}\E_\theta B_k
+
\E_\theta C_U^{\rm ext}.
\end{equation}

We now bound the four terms on the right-hand side. First,
Assumption~\ref{ass:loss} gives
\[
|u_0R_\theta^*|
\le
\overline R u_0.
\]
For the policy-loss term,
\begin{align*}
0
&\le
\sum_{k<K}
\ell_k
\E_\theta\Loss_\theta(\widehat\theta_k)
\\
&\le
L\sum_{k<K}
\ell_k
\E_\theta
\|\widehat\theta_k-\theta\|^2
\\
&=
L\sum_{k<K}\ell_k r_k.
\end{align*}

Next, by the corrector growth bound in
Assumption~\ref{ass:frozen} and Cauchy--Schwarz,
\begin{align*}
|\E_\theta B_k|
&\le
\E_\theta
\left|
V_{\theta,\widehat\theta_k}
(Y_{u_k},q_{u_k})
\right|
+
\E_\theta
\left|
V_{\theta,\widehat\theta_k}
(Y_{v_k},q_{v_k})
\right|
\\
&\le
A\E_\theta\Wgt(Y_{u_k})
+
A\E_\theta\Wgt(Y_{v_k})
\\
&\le
2A\sqrt{M_2}.
\end{align*}
Therefore
\[
\sum_{k<K}|\E_\theta B_k|
\le
2A\sqrt{M_2}\,K.
\]

Finally, the uniform bounds on entry and liquidation costs and on
the expected reset cost at each update imply that, for constants
$C_{\rm ext},C_{\rm reset}<\infty$ independent of
$U$ and $\theta$,
\[
\E_\theta C_U^{\rm ext}
\le
C_{\rm ext}+C_{\rm reset}K.
\]
Applying the triangle inequality to
\eqref{eq:basic-gap-proof} gives
\[
|\Gap_\theta(U)|
\le
\overline R u_0
+
C_{\rm ext}
+
\bigl(2A\sqrt{M_2}+C_{\rm reset}\bigr)K
+
L\sum_{k<K}\ell_k r_k.
\]
Thus \eqref{eq:basic-transfer} follows after setting
\[
C_0:=C_{\rm ext},
\qquad
C_1:=2A\sqrt{M_2}+C_{\rm reset}.
\]

If $U\le u_0$, the uninformed trader remains flat, so
$\Pi_U=0$ and
\[
|\Gap_\theta(U)|
=
U|R_\theta^*|
\le
\overline R U.
\]
Combining the two cases gives the factor
$\overline R\min(U,u_0)$ in
\eqref{eq:basic-transfer}.

If Assumption~\ref{ass:benchmark} also holds, then
\eqref{eq:regret-gap-identity} gives
\[
\Reg_\theta(U)
=
\Gap_\theta(U)
+
\bigl[\Value_\theta(U)-UR_\theta^*\bigr].
\]
Since $\Reg_\theta(U)\ge0$ and
\[
\left|
\Value_\theta(U)-UR_\theta^*
\right|
\le C_F,
\]
we obtain
\[
0\le
\Reg_\theta(U)
\le
|\Gap_\theta(U)|+C_F,
\]
and \eqref{eq:basic-regret} follows from
\eqref{eq:basic-transfer}.
\end{proof}

Geometric epochs and risk $r_k\le C/u_k$ give logarithmic bounds. But the endpoint correction is also of logarithmic order here, obscuring the leading constant. Retaining its sign before summation gives a sharper result.

\section{Reset-compatible correctors and sharp transfer}\label{sec:stable}
\subsection{Correctors across policy updates}
When the policy changes, the incoming position need not be
admissible for the new policy and may have to be reset at a
transaction cost. The next assumption extends the corrector so that
this reset cost is incorporated into its value. It also requires the
extended corrector to vary smoothly with the policy index.
\begin{assumption}[Reset compatibility and stability]\label{ass:stable}
For each $(\theta,\eta)$ there is an extension $\overline V_{\theta,\eta}$ to $\mathsf E\times\mathcal Q$ that agrees with $V_{\theta,\eta}$ on continuation states and obeys~\eqref{eq:weight}. A measurable reset map $\mathcal R_\eta(y,q)$ produces an admissible new mode and satisfies
\begin{equation}\label{eq:reset-compatibility}
\overline V_{\theta,\eta}(y,q)
=V_{\theta,\eta}(y,\mathcal R_\eta(y,q))
-k(y,q,\mathcal R_\eta(y,q)).
\end{equation}
The implementation uses this reset map. For some $L_V<\infty$,
\begin{equation}\label{eq:lipschitz}
|\overline V_{\theta,\eta}(y,q)-\overline V_{\theta,\xi}(y,q)|
\le L_V\Wgt(y)\|\eta-\xi\|,
\qquad \theta,\eta,\xi\in\Theta.
\end{equation}
Initial entry and terminal liquidation still have bounded expected costs. Update costs are integrable and are the actual costs in~\eqref{eq:reset-compatibility}.
\end{assumption}

An inadmissible incoming position is valued after the immediate reset, net of its cost. For bands, this leads to the minimal-reset rule. A forced contrarian reset can fail compatibility even when the band is unchanged: for a long position at $0<x<h_\theta^*$, its correction is $\overline V_{\theta,-}(x)-\overline V_{\theta,+}(x)-2c<0$, although the parameter increment is zero. The corresponding diffusion-band calculation is given in Section 4; see also ~\eqref{eq:obstacle-difference}. The main cumulative loss term is the blockwise sum of expected stationary policy losses.

\begin{theorem}[Stable transfer with a variation remainder]\label{thm:stable}
Suppose Assumptions~\ref{ass:frozen}, \ref{ass:loss}, and~\ref{ass:stable} hold. For $U>u_0$, define
\begin{equation}\label{eq:stat-component}
S_\theta(U)=\sum_{k<K}\ell_k\E_\theta\Loss_\theta(\widehat\theta_k),
\qquad
\delta_k=\left(\E_\theta\|\widehat\theta_k-\widehat\theta_{k-1}\|^2\right)^{1/2}.
\end{equation}
There is a constant $C_E$, independent of $U$ and $\theta$, such that
\begin{align}
\left|\Gap_\theta(U)-u_0R_\theta^*-S_\theta(U)\right|
&\le C_E+L_V\sum_{k=1}^{K-1}\E_\theta[
\Wgt(Y_{u_k})\|\widehat\theta_k-\widehat\theta_{k-1}\|]\label{eq:stable-exact}\\
&\le C_E+L_V\sqrt{M_2}\sum_{k=1}^{K-1}\delta_k.\label{eq:stable-bound}
\end{align}
In particular, if $\sup_{\theta}\sum_{k\ge1}\delta_k<\infty$, then, uniformly in $U$ and $\theta$,
\begin{equation}\label{eq:bounded-remainder}
\Gap_\theta(U)=u_0R_\theta^*+S_\theta(U)+O(1).
\end{equation}
The bounded term is the aggregate correction after costs and endpoint values are combined; it is not a bound on total transaction costs. If Assumption~\ref{ass:benchmark} also holds, the bounds~\eqref{eq:stable-exact}--\eqref{eq:stable-bound} hold with $\Reg_\theta(U)$ in place of $\Gap_\theta(U)$ and $C_E+C_F$ in place of $C_E$. In particular, summable variation gives
\begin{equation}\label{eq:regret-statistical-decomposition}
\Reg_\theta(U)=u_0R_\theta^*+S_\theta(U)+O(1).
\end{equation}
\end{theorem}
\begin{proof}
Let $q_k^-$ denote the position immediately before the update at
$u_k$, and let $q_k^+$ denote the position immediately after the
reset into the new policy. Write
\[
C_k
=
k(Y_{u_k},q_k^-,q_k^+)
\]
for the corresponding reset cost.

Consider an internal epoch $u_k$, $1\le k\le K-1$. The terminal
corrector from the preceding block, the initial corrector from the
new block, and the reset cost enter the blockwise sum through
\[
V_{\theta,\widehat\theta_k}(Y_{u_k},q_k^+)
-
V_{\theta,\widehat\theta_{k-1}}(Y_{u_k},q_k^-)
-
C_k.
\]
By reset compatibility for the new policy,
\[
\overline V_{\theta,\widehat\theta_k}
   (Y_{u_k},q_k^-)
=
V_{\theta,\widehat\theta_k}
   (Y_{u_k},q_k^+)
-
C_k.
\]
Moreover, $q_k^-$ is admissible for the old policy, so the extension
agrees there with the original corrector:
\[
\overline V_{\theta,\widehat\theta_{k-1}}
   (Y_{u_k},q_k^-)
=
V_{\theta,\widehat\theta_{k-1}}
   (Y_{u_k},q_k^-).
\]
Hence the three terms at $u_k$ combine exactly as
\begin{align}
&V_{\theta,\widehat\theta_k}(Y_{u_k},q_k^+)
-
V_{\theta,\widehat\theta_{k-1}}(Y_{u_k},q_k^-)
-
C_k
\nonumber\\
&\qquad =
\overline V_{\theta,\widehat\theta_k}
   (Y_{u_k},q_k^-)
-
\overline V_{\theta,\widehat\theta_{k-1}}
   (Y_{u_k},q_k^-).
\label{eq:noname}
\end{align}
The important point is that the two correctors on the right are now
evaluated at the same state and the same incoming position; only the
policy index changes.

Apply the frozen-policy identity on every block
$[u_k,v_k]$. Summing the resulting identities and using the
cancellation above gives
\begin{align}
\Pi_U
={}&
\sum_{k<K}\ell_k R_\theta(\widehat\theta_k)
+
\sum_{k<K}M_k
+
V_{\theta,\widehat\theta_0}(Y_{u_0},q_0^+)
-
V_{\theta,\widehat\theta_{K-1}}(Y_U,q_U)
\nonumber\\
&\quad
-C_{\rm entry}-C_{\rm exit}
\nonumber\\
&\quad
+
\sum_{k=1}^{K-1}
\Big[
\overline V_{\theta,\widehat\theta_k}
   (Y_{u_k},q_k^-)
-
\overline V_{\theta,\widehat\theta_{k-1}}
   (Y_{u_k},q_k^-)
\Big].
\label{eq:pathwise-telescope}
\end{align}
Here $C_{\rm entry}$ and $C_{\rm exit}$ denote the transaction
costs of entering the first active position and liquidating the
terminal position, respectively; they are the exterior analogues
of the reset costs $C_k$ at internal update epochs. All reset costs
at internal epochs have already been absorbed into the differences
of extended correctors in the last line.

Since $\widehat\theta_k$ and the block-entry mode are
$\mathcal F_{u_k}$-measurable, the martingale property in
Assumption~\ref{ass:frozen} gives
\[
\E_\theta M_k=0.
\]
Taking expectations in \eqref{eq:pathwise-telescope}, subtracting from $UR_\theta^*$, and
using
\[
\sum_{k<K}\ell_k=U-u_0
\]
therefore gives
\begin{align*}
G_\theta(U)
={}&
u_0R_\theta^*
+
\sum_{k<K}
\ell_k
\E_\theta
\big[
R_\theta^*-R_\theta(\widehat\theta_k)
\big]
+
E_\theta^{\rm ext}(U)
\\
&\quad
-
\sum_{k=1}^{K-1}
\E_\theta
\Big[
\overline V_{\theta,\widehat\theta_k}
   (Y_{u_k},q_k^-)
-
\overline V_{\theta,\widehat\theta_{k-1}}
   (Y_{u_k},q_k^-)
\Big],
\end{align*}
where
\[
E_\theta^{\rm ext}(U)
:=
-\E_\theta
V_{\theta,\widehat\theta_0}(Y_{u_0},q_0^+)
+
\E_\theta
V_{\theta,\widehat\theta_{K-1}}(Y_U,q_U)
+
\E_\theta(C_{\rm entry}+C_{\rm exit}).
\]
By the definition of $\Lambda_\theta$,
\[
\sum_{k<K}
\ell_k
\E_\theta
\big[
R_\theta^*-R_\theta(\widehat\theta_k)
\big]
=
S_\theta(U).
\]
Thus
\begin{align}
G_\theta(U)-u_0R_\theta^*-S_\theta(U)
={}&
E_\theta^{\rm ext}(U)
\nonumber\\
&-
\sum_{k=1}^{K-1}
\E_\theta
\Big[
\overline V_{\theta,\widehat\theta_k}
   (Y_{u_k},q_k^-)
-
\overline V_{\theta,\widehat\theta_{k-1}}
   (Y_{u_k},q_k^-)
\Big].
\tag{*}
\end{align}

We now bound the two terms on the right. The growth bound on the
correctors and the moment assumption imply
\[
\E_\theta
\left|
V_{\theta,\eta}(Y_u,q)
\right|
\le
A\E_\theta W(Y_u)
\le
A\sqrt{M_2}.
\]
Together with the uniform bounds on entry and liquidation costs, this
gives a constant $C_E<\infty$, independent of $U$ and $\theta$, such
that
\[
|E_\theta^{\rm ext}(U)|\le C_E.
\]

For each internal epoch, the stability condition in Assumption~3.1
gives, pathwise,
\begin{align*}
&
\left|
\overline V_{\theta,\widehat\theta_k}
   (Y_{u_k},q_k^-)
-
\overline V_{\theta,\widehat\theta_{k-1}}
   (Y_{u_k},q_k^-)
\right|
\\
&\qquad\le
L_V W(Y_{u_k})
\|\widehat\theta_k-\widehat\theta_{k-1}\|.
\end{align*}
Applying the triangle inequality to $(*)$ therefore yields
\[
\left|
G_\theta(U)-u_0R_\theta^*-S_\theta(U)
\right|
\le
C_E
+
L_V
\sum_{k=1}^{K-1}
\E_\theta
\left[
W(Y_{u_k})
\|\widehat\theta_k-\widehat\theta_{k-1}\|
\right],
\]
which is the first bound.

For the second bound, Cauchy--Schwarz gives
\begin{align*}
&
\E_\theta
\left[
W(Y_{u_k})
\|\widehat\theta_k-\widehat\theta_{k-1}\|
\right]
\\
&\qquad\le
\bigl(\E_\theta W(Y_{u_k})^2\bigr)^{1/2}
\bigl(
\E_\theta
\|\widehat\theta_k-\widehat\theta_{k-1}\|^2
\bigr)^{1/2}
\\
&\qquad\le
\sqrt{M_2}\,\delta_k.
\end{align*}
Consequently,
\[
\left|
G_\theta(U)-u_0R_\theta^*-S_\theta(U)
\right|
\le
C_E
+
L_V\sqrt{M_2}
\sum_{k=1}^{K-1}\delta_k.
\]
No independence between $Y_{u_k}$ and the estimates is used here.

If
\[
\sup_{\theta\in\Theta}\sum_{k\ge1}\delta_k<\infty,
\]
the right-hand side is uniformly bounded in $U$ and $\theta$, and
hence
\[
G_\theta(U)
=
u_0R_\theta^*
+
S_\theta(U)
+
O(1).
\]

Finally, under Assumption~\ref{ass:benchmark},
\[
\Reg_\theta(U)
=
G_\theta(U)
+
\bigl[
\mathsf F_\theta(U)-UR_\theta^*
\bigr].
\]
Therefore
\begin{align*}
&
\left|
\Reg_\theta(U)-u_0R_\theta^*-S_\theta(U)
\right|
\\
&\qquad\le
\left|
G_\theta(U)-u_0R_\theta^*-S_\theta(U)
\right|
+
\left|
\mathsf F_\theta(U)-UR_\theta^*
\right|
\\
&\qquad\le
C_E+C_F
+
L_V\sqrt{M_2}
\sum_{k=1}^{K-1}\delta_k.
\end{align*}
This proves the regret assertions and, under summable variation,
\[
\Reg_\theta(U)
=
u_0R_\theta^*
+
S_\theta(U)
+
O(1).
\]
\end{proof}

\subsection{Rates and the choice of update schedule}
We now apply Theorem \ref{thm:stable} to relate estimation rates and update
schedules to the resulting order of trading regret.
\begin{corollary}[Geometric epochs]\label{cor:rates}
Under Theorem~\ref{thm:stable}, suppose
$\sup_\theta\E_\theta\|\widehat\theta(u)-\theta\|^2\le C u^{-\alpha}$ for $u\ge u_0$, with $\alpha>0$. For $u_k=u_0\rho^k$, the variation remainder is bounded and
\begin{equation}\label{eq:rate-regimes}
\sup_\theta|\Gap_\theta(U)|=
\begin{cases}
O(U^{1-\alpha}),&0<\alpha<1,\\
O(\log U),&\alpha=1,\\
O(1),&\alpha>1.
\end{cases}
\end{equation}
Under Assumption~\ref{ass:benchmark}, the same orders bound $\sup_\theta\Reg_\theta(U)$. For polynomial epochs $u_k=u_0(k+1)^p$, summability of the variation follows from this risk bound whenever $p\alpha>2$. More precise increment bounds can weaken that requirement.
\end{corollary}
\begin{proof}
Write
\[
r_k
=
\E_\theta
\|\widehat\theta_k-\theta\|^2.
\]
By assumption,
\[
r_k
\le
C u_k^{-\alpha}.
\]
Moreover, by the $L^2$ triangle inequality,
\begin{align*}
\delta_k
&=
\bigl(
\E_\theta
\|\widehat\theta_k-\widehat\theta_{k-1}\|^2
\bigr)^{1/2}
\\
&\le
\bigl(
\E_\theta
\|\widehat\theta_k-\theta\|^2
\bigr)^{1/2}
+
\bigl(
\E_\theta
\|\widehat\theta_{k-1}-\theta\|^2
\bigr)^{1/2}
\\
&=
\sqrt{r_k}+\sqrt{r_{k-1}}.
\end{align*}

First consider geometric epochs,
\[
u_k=u_0\rho^k,
\qquad \rho>1.
\]
Then
\[
\delta_k
\le
C^{1/2}
\left(
u_k^{-\alpha/2}
+
u_{k-1}^{-\alpha/2}
\right)
\le
C_1\rho^{-\alpha k/2},
\]
for a constant $C_1$ independent of $k$ and $\theta$. Hence
\[
\sum_{k\ge1}\delta_k
\le
C_1\sum_{k\ge1}\rho^{-\alpha k/2}
<\infty.
\]
Thus the variation remainder in Theorem~3.2 is uniformly bounded, and
\[
G_\theta(U)
=
u_0R_\theta^*
+
S_\theta(U)
+
O(1),
\]
uniformly in $\theta$ and $U$.

It remains to bound the statistical loss term. By the quadratic-loss
assumption,
\[
S_\theta(U)
=
\sum_{k<K}
\ell_k
\E_\theta
\Lambda_\theta(\widehat\theta_k)
\le
L\sum_{k<K}\ell_k r_k.
\]
For geometric epochs,
\[
u_{k+1}-u_k
=
(\rho-1)u_k,
\]
and the last, possibly incomplete, block satisfies the same upper
bound. Therefore
\begin{align*}
S_\theta(U)
&\le
LC(\rho-1)
\sum_{k<K}
u_k^{1-\alpha}
\\
&=
C_2
\sum_{k<K}
\rho^{k(1-\alpha)}.
\end{align*}

We now distinguish the three cases.

If $0<\alpha<1$, this is an increasing geometric sum. Since
\[
u_{K-1}<U\le u_K,
\]
we have
\[
\sum_{k<K}\rho^{k(1-\alpha)}
=
O\!\left(
\rho^{K(1-\alpha)}
\right)
=
O\!\left(
U^{1-\alpha}
\right).
\]
Hence
\[
S_\theta(U)=O(U^{1-\alpha}).
\]

If $\alpha=1$, each term in the sum is bounded by a constant, so
\[
S_\theta(U)=O(K).
\]
Since
\[
K
=
\frac{\log U}{\log\rho}
+
O(1),
\]
it follows that
\[
S_\theta(U)=O(\log U).
\]

If $\alpha>1$, the series is summable:
\[
\sum_{k\ge0}\rho^{k(1-\alpha)}<\infty.
\]
Thus
\[
S_\theta(U)=O(1).
\]

Combining these estimates with the bounded variation remainder and
the bounded initial term $u_0R_\theta^*$ gives
\[
\sup_{\theta\in\Theta}|G_\theta(U)|
=
\begin{cases}
O(U^{1-\alpha}), & 0<\alpha<1,\\[3pt]
O(\log U), & \alpha=1,\\[3pt]
O(1), & \alpha>1.
\end{cases}
\]
For $U\le u_0$ the same conclusion is immediate because the trader
remains flat and $|G_\theta(U)|\le RU$.

Under Assumption~\ref{ass:benchmark},
\[
\Reg_\theta(U)
=
G_\theta(U)
+
\bigl[
\mathsf F_\theta(U)-UR_\theta^*
\bigr],
\]
and the second term is uniformly bounded. Therefore the same three
orders hold for
$\sup_{\theta\in\Theta}\Reg_\theta(U)$.

Finally, consider polynomial epochs
\[
u_k=u_0(k+1)^p.
\]
The same $L^2$ triangle inequality gives
\begin{align*}
\delta_k
&\le
\sqrt C
\left(
u_k^{-\alpha/2}
+
u_{k-1}^{-\alpha/2}
\right)
\\
&=
O\!\left(
k^{-p\alpha/2}
\right).
\end{align*}
Consequently,
\[
\sum_{k\ge1}\delta_k<\infty
\]
whenever
\[
\frac{p\alpha}{2}>1,
\]
or equivalently
\[
p\alpha>2.
\]
This condition uses only the marginal risk bound. Sharper bounds on
the estimator increments can yield summability under weaker
conditions.
\end{proof}

The case $\alpha>1$ requires an estimation rate faster than the usual reciprocal-time drift risk. We now turn to the reciprocal-time case.

\begin{theorem}[Leading constants for finite-horizon trading regret]\label{thm:sharp}
Fix an interior parameter $\theta$. Assume the hypotheses of Theorem~\ref{thm:stable}, the informed-benchmark condition in Assumption~\ref{ass:benchmark}, summable $\delta_k$, and that $\eta\mapsto\Loss_\theta(\eta)$ is twice differentiable at $\theta$, with Hessian $A_\theta$. Suppose
\begin{equation}\label{eq:clt-assumption}
\sqrt{u}(\widehat\theta(u)-\theta)\Rightarrow N(0,\Sigma_\theta),
\qquad \{u\|\widehat\theta(u)-\theta\|^2:u\ge u_0\}
\text{ is uniformly integrable}.
\end{equation}
Put $\kappa_\theta=\tfrac12\tr(A_\theta\Sigma_\theta)$. Then
\begin{equation}\label{eq:local-constant}
u\E_\theta\Loss_\theta(\widehat\theta(u))\longrightarrow\kappa_\theta.
\end{equation}
For geometric epochs $u_k=u_0\rho^k$,
\begin{equation}\label{eq:geometric-constant}
\frac{\Reg_\theta(U)}{\log U}
\longrightarrow \frac{\rho-1}{\log\rho}\kappa_\theta.
\end{equation}
For polynomial epochs $u_k=u_0(k+1)^p$, $p>0$, provided $\sum\delta_k<\infty$,
\begin{equation}\label{eq:polynomial-constant}
\frac{\Reg_\theta(U)}{\log U}
\longrightarrow\kappa_\theta.
\end{equation}
These are leading constants for the nonnegative trading regret in~\eqref{eq:genuine-regret}, not merely for $S_\theta$ or for a signed rate benchmark. Without Assumption~\ref{ass:benchmark}, the same proof yields the two limits only with $\Gap_\theta(U)$ in the numerators. No minimax lower bound is asserted.
\end{theorem}
\begin{proof}
We first prove the local asymptotic loss formula.
Since $\Lambda_\theta(\eta)\ge0$ and $\eta=\theta$ is an interior
minimizer,
\[
\Lambda_\theta(\theta)=0,
\qquad
\nabla_\eta\Lambda_\theta(\theta)=0.
\]
By twice differentiability at $\theta$,
\[
\Lambda_\theta(\theta+h)
=
\frac12 h^\top A_\theta h
+
o(\|h\|^2)
\qquad (h\to0).
\]
Let
\[
X_u
:=
\sqrt{u}\,(\widehat\theta(u)-\theta).
\]
Then
\[
X_u\Rightarrow Z,
\qquad
Z\sim N(0,\Sigma_\theta),
\]
and the assumed uniform integrability is precisely that
$\{\|X_u\|^2:u\ge u_0\}$ is uniformly integrable.

Since the CLT implies
$\widehat\theta(u)\to\theta$ in probability, the Taylor expansion gives
\[
u\Lambda_\theta(\widehat\theta(u))
=
\frac12 X_u^\top A_\theta X_u
+
u\,o\!\left(
\|\widehat\theta(u)-\theta\|^2
\right).
\]
We claim that the remainder converges to zero in $L^1$.
Indeed, for every $\varepsilon>0$ there is $\delta>0$ such that
\[
\left|
\Lambda_\theta(\theta+h)
-
\frac12 h^\top A_\theta h
\right|
\le
\varepsilon\|h\|^2
\]
whenever $\|h\|\le\delta$. On this event the scaled remainder is bounded
by
\[
\varepsilon\|X_u\|^2.
\]
On the complementary event, Assumption~2.2 and boundedness of
$A_\theta$ give, for a constant $C$,
\[
u\left|
\Lambda_\theta(\widehat\theta(u))
-
\frac12
(\widehat\theta(u)-\theta)^\top
A_\theta
(\widehat\theta(u)-\theta)
\right|
\le
C\|X_u\|^2.
\]
Since
\[
\P_\theta
\bigl(
\|\widehat\theta(u)-\theta\|>\delta
\bigr)
\longrightarrow0
\]
and $\{\|X_u\|^2\}$ is uniformly integrable, the contribution of this
complementary event tends to zero. Hence
\[
\E_\theta
\left|
u\Lambda_\theta(\widehat\theta(u))
-
\frac12 X_u^\top A_\theta X_u
\right|
\longrightarrow0.
\]

The same uniform-integrability assumption implies uniform
integrability of $X_u^\top A_\theta X_u$. Therefore convergence in
distribution yields
\begin{align*}
u\E_\theta\Lambda_\theta(\widehat\theta(u))
&\longrightarrow
\frac12
\E\bigl[Z^\top A_\theta Z\bigr]
\\
&=
\frac12\tr(A_\theta\Sigma_\theta)
=
\kappa_\theta.
\end{align*}
This proves
\[
u\E_\theta\Lambda_\theta(\widehat\theta(u))
\longrightarrow
\kappa_\theta.
\]

We now transfer this local loss asymptotic to cumulative trading
regret. By Theorem~3.2, Assumption~\ref{ass:benchmark}, and the summability of
$\delta_k$,
\[
\Reg_\theta(U)
=
u_0R_\theta^*
+
S_\theta(U)
+
O(1),
\]
where
\[
S_\theta(U)
=
\sum_{k<K}
\ell_k
\E_\theta
\Lambda_\theta(\widehat\theta_k).
\]
Thus only the asymptotic behavior of $S_\theta(U)$ remains to be
determined.

First consider geometric epochs
\[
u_k=u_0\rho^k,
\qquad \rho>1.
\]
For every complete block,
\[
\ell_k
=
u_{k+1}-u_k
=
(\rho-1)u_k.
\]
Since
\[
u_k
\E_\theta
\Lambda_\theta(\widehat\theta_k)
=
\kappa_\theta+o(1),
\]
we obtain
\[
\ell_k
\E_\theta
\Lambda_\theta(\widehat\theta_k)
=
(\rho-1)
\bigl[
\kappa_\theta+o(1)
\bigr].
\]
Hence, summing over complete blocks,
\[
S_\theta(U)
=
(\rho-1)\kappa_\theta K
+
o(K)
+
O(1).
\]
The final $O(1)$ term accounts for the last possibly incomplete block.
Indeed,
\[
0\le \ell_{K-1}\le(\rho-1)u_{K-1},
\]
while
\[
u_{K-1}
\E_\theta
\Lambda_\theta(\widehat\theta_{K-1})
\]
is bounded for large $K$ by the convergence just proved.

Since
\[
K
=
\frac{\log U}{\log\rho}
+
O(1),
\]
it follows that
\[
S_\theta(U)
=
\frac{\rho-1}{\log\rho}
\kappa_\theta\log U
+
o(\log U).
\]
The bounded correction in the transfer formula and the initial term
$u_0R_\theta^*$ are negligible after division by $\log U$. Therefore
\[
\frac{\Reg_\theta(U)}{\log U}
\longrightarrow
\frac{\rho-1}{\log\rho}\kappa_\theta.
\]

Now consider polynomial epochs
\[
u_k=u_0(k+1)^p,
\qquad p>0.
\]
For a complete block,
\[
\frac{u_{k+1}-u_k}{u_k}
=
\frac{(k+2)^p-(k+1)^p}{(k+1)^p}.
\]
A Taylor expansion gives
\[
\frac{u_{k+1}-u_k}{u_k}
=
\frac{p}{k+1}
+
O((k+1)^{-2}).
\]
Using again
\[
u_k
\E_\theta
\Lambda_\theta(\widehat\theta_k)
=
\kappa_\theta+o(1),
\]
we obtain
\begin{align*}
\ell_k
\E_\theta
\Lambda_\theta(\widehat\theta_k)
&=
\frac{\ell_k}{u_k}
\bigl[
\kappa_\theta+o(1)
\bigr]
\\
&=
\frac{p\kappa_\theta}{k+1}
+
\frac{o(1)}{k+1}
+
O((k+1)^{-2}).
\end{align*}
Consequently,
\begin{align*}
S_\theta(U)
&=
p\kappa_\theta
\sum_{k<K}\frac{1}{k+1}
+
o(\log K)
+
O(1)
\\
&=
p\kappa_\theta\log K
+
o(\log K).
\end{align*}
Here
\[
\sum_{k<K}\frac{o(1)}{k+1}
=
o(\log K),
\]
which follows directly from the weighted Ces\`aro argument.

The last incomplete block is negligible. Indeed,
\[
0\le
\frac{\ell_{K-1}}{u_{K-1}}
\le
\frac{u_K-u_{K-1}}{u_{K-1}}
=
O(K^{-1}),
\]
and
\[
u_{K-1}
\E_\theta
\Lambda_\theta(\widehat\theta_{K-1})
=
O(1),
\]
so its contribution is $O(K^{-1})$.

Finally, since
\[
u_{K-1}<U\le u_K,
\]
we have
\[
\log U
=
p\log K
+
O(1).
\]
Therefore
\[
S_\theta(U)
=
\kappa_\theta\log U
+
o(\log U).
\]
Using once more
\[
\Reg_\theta(U)
=
u_0R_\theta^*
+
S_\theta(U)
+
O(1),
\]
we conclude that
\[
\frac{\Reg_\theta(U)}{\log U}
\longrightarrow
\kappa_\theta.
\]

Without Assumption~\ref{ass:benchmark}, the same argument applies to
$G_\theta(U)$ through Theorem~3.2, but not to the finite-horizon
trading regret.
\end{proof}

These limits give $\Reg_\theta(U)=a_\theta\log U+o(\log U)$. The bounded remainder in~\eqref{eq:regret-statistical-decomposition} is relative to the exact sum $S_\theta(U)$, not to $a_\theta\log U$.

\begin{remark}[Boundary parameters and higher moments]
In one dimension, interval projection at an endpoint replaces a centered normal limit by its positive or negative part. When the unprojected limit is $N(0,\Sigma_\theta)$ and the same uniform-integrability condition holds, the constant is $\kappa_\theta/2$. For a general multidimensional constrained parameter set, the appropriate quantity is the second moment of the projected limit, not a universal factor of one half.
\end{remark}

\subsection{Stationary correctors and fixed-interval refreshes}
Fixed-interval updates expose the limitation of first-order stability: Gaussian score increments are of order $u_k^{-1}$ in $L^2$, whose sum diverges. The diffusion correctors below are stationary at the informed band, supplying an extra factor of estimation error.

\begin{assumption}[Second-order corrector stability]\label{ass:stationary}
The extensions are given a fixed normalization and, for $L_2<\infty$, satisfy
\begin{equation}\label{eq:second-order-corrector}
|\overline V_{\theta,\eta}(y,q)-\overline V_{\theta,\xi}(y,q)|
\le L_2\Wgt(y)(\|\eta-\theta\|+\|\xi-\theta\|)\|\eta-\xi\|.
\end{equation}
This is additional to reset compatibility. It is not inferred from the quadratic policy-loss assumption. An arbitrary parameter-dependent additive normalization of the correctors need not retain~\eqref{eq:second-order-corrector}.
\end{assumption}

\begin{theorem}[Second-order transfer]\label{thm:second-order}
Assume the frozen-policy identity, quadratic policy loss, reset compatibility, and Assumption~\ref{ass:stationary}. Put
\[
e_k=\|\widehat\theta_k-\theta\|_{L^4(\Pp_\theta)},\qquad
d_k=\|\widehat\theta_k-\widehat\theta_{k-1}\|_{L^4(\Pp_\theta)}.
\]
For $U>u_0$,
\begin{equation}\label{eq:second-order-transfer}
|\Gap_\theta(U)-u_0R_\theta^*-S_\theta(U)|
\le C_E+L_2\sqrt{M_2}\sum_{k=1}^{K-1}(e_k+e_{k-1})d_k.
\end{equation}
The same inequality holds for $\Reg_\theta$ after adding $C_F$ when Assumption~\ref{ass:benchmark} holds. In particular, summability of the displayed products gives a bounded correction, even if $\sum_k\delta_k=\infty$.
\end{theorem}
\begin{proof}
Start from the pathwise telescoping identity
\eqref{eq:pathwise-telescope} established in the proof of
Theorem~3.2. Taking expectations exactly as there gives
\begin{align}
G_\theta(U)-u_0R_\theta^*-S_\theta(U)
={}&
E_\theta^{\rm ext}(U)
\nonumber\\
&-
\sum_{k=1}^{K-1}
\E_\theta
\Big[
\overline V_{\theta,\widehat\theta_k}
   (Y_{u_k},q_k^-)
-
\overline V_{\theta,\widehat\theta_{k-1}}
   (Y_{u_k},q_k^-)
\Big],
\label{eq:second-order-gap-decomp}
\end{align}
where $E_\theta^{\rm ext}(U)$ contains the initial and terminal
correctors together with the entry and liquidation costs. As in
Theorem~3.2, the growth and moment bounds on the correctors and the
uniform bounds on the exterior costs imply
\[
|E_\theta^{\rm ext}(U)|\le C_E
\]
for a constant $C_E$ independent of $U$ and $\theta$.

The difference from Theorem~3.2 lies in how the parameter-change
terms in \eqref{eq:second-order-gap-decomp} are estimated. The
first-order stability bound would give a term proportional to
$\|\widehat\theta_k-\widehat\theta_{k-1}\|$. Under
Assumption~3.6, however,
\begin{align*}
&
\left|
\overline V_{\theta,\widehat\theta_k}
   (Y_{u_k},q_k^-)
-
\overline V_{\theta,\widehat\theta_{k-1}}
   (Y_{u_k},q_k^-)
\right|
\\
&\qquad\le
L_2 W(Y_{u_k})
\Big(
\|\widehat\theta_k-\theta\|
+
\|\widehat\theta_{k-1}-\theta\|
\Big)
\|\widehat\theta_k-\widehat\theta_{k-1}\|.
\end{align*}
Hence, by the triangle inequality in
\eqref{eq:second-order-gap-decomp},
\begin{align*}
&
\left|
G_\theta(U)-u_0R_\theta^*-S_\theta(U)
\right|
\\
&\qquad\le
C_E
+
L_2
\sum_{k=1}^{K-1}
\E_\theta
\Big[
W(Y_{u_k})
\Big(
\|\widehat\theta_k-\theta\|
+
\|\widehat\theta_{k-1}-\theta\|
\Big)
\|\widehat\theta_k-\widehat\theta_{k-1}\|
\Big].
\end{align*}

We now bound each expectation without imposing any independence
between the state and the estimates. H\"older's inequality with
exponents $2,4,4$ gives
\begin{align*}
&
\E_\theta
\Big[
W(Y_{u_k})
\|\widehat\theta_k-\theta\|
\|\widehat\theta_k-\widehat\theta_{k-1}\|
\Big]
\\
&\qquad\le
\|W(Y_{u_k})\|_{L^2(\Pp_\theta)}
\,
\|\widehat\theta_k-\theta\|_{L^4(\Pp_\theta)}
\,
\|\widehat\theta_k-\widehat\theta_{k-1}\|_{L^4(\Pp_\theta)}
\\
&\qquad\le
\sqrt{M_2}\,e_k d_k.
\end{align*}
Similarly,
\[
\E_\theta
\Big[
W(Y_{u_k})
\|\widehat\theta_{k-1}-\theta\|
\|\widehat\theta_k-\widehat\theta_{k-1}\|
\Big]
\le
\sqrt{M_2}\,e_{k-1}d_k.
\]
Adding the two estimates yields
\[
\E_\theta
\Big[
W(Y_{u_k})
\Big(
\|\widehat\theta_k-\theta\|
+
\|\widehat\theta_{k-1}-\theta\|
\Big)
\|\widehat\theta_k-\widehat\theta_{k-1}\|
\Big]
\le
\sqrt{M_2}\,(e_k+e_{k-1})d_k.
\]
Substitution into the preceding inequality gives
\[
\left|
G_\theta(U)-u_0R_\theta^*-S_\theta(U)
\right|
\le
C_E
+
L_2\sqrt{M_2}
\sum_{k=1}^{K-1}
(e_k+e_{k-1})d_k,
\]
which proves the stated bound.

In particular, if
\[
\sum_{k\ge1}(e_k+e_{k-1})d_k<\infty,
\]
then the entire correction is uniformly bounded and
\[
G_\theta(U)
=
u_0R_\theta^*
+
S_\theta(U)
+
O(1).
\]
Notice that this conclusion does not require
$\sum_k\delta_k<\infty$. The additional factors
$e_k+e_{k-1}$ supplied by second-order corrector stability can make
the correction summable even when the first-order variation is not.

Finally, suppose Assumption~\ref{ass:benchmark} holds. Using
\[
\Reg_\theta(U)
=
G_\theta(U)
+
\bigl[
\mathsf F_\theta(U)-UR_\theta^*
\bigr],
\]
we obtain
\begin{align*}
&
\left|
\Reg_\theta(U)-u_0R_\theta^*-S_\theta(U)
\right|
\\
&\qquad\le
\left|
G_\theta(U)-u_0R_\theta^*-S_\theta(U)
\right|
+
\left|
\mathsf F_\theta(U)-UR_\theta^*
\right|
\\
&\qquad\le
C_E+C_F
+
L_2\sqrt{M_2}
\sum_{k=1}^{K-1}
(e_k+e_{k-1})d_k.
\end{align*}
This proves the regret assertion.
\end{proof}

\begin{corollary}[Fixed-interval parameter updates]\label{cor:fixed-refresh}
Suppose Theorem~\ref{thm:second-order} and Assumption~\ref{ass:benchmark} hold, and use $u_k=u_0+k\delta$ for fixed $u_0,\delta>0$. Assume, uniformly in $\theta$, that
\begin{equation}\label{eq:fixed-refresh-moments}
\|\widehat\theta(u)-\theta\|_4\le C u^{-1/2},\qquad
\|\widehat\theta(u+\delta)-\widehat\theta(u)\|_4\le C_\delta/u
\quad(u\ge u_0).
\end{equation}
Then $\Reg_\theta(U)=u_0R_\theta^*+S_\theta(U)+O(1)$ and $\Reg_\theta(U)=O(\log U)$. At an interior parameter satisfying the CLT and uniform-integrability hypotheses of Theorem~\ref{thm:sharp},
\begin{equation}\label{eq:fixed-refresh-leading}
\frac{\Reg_\theta(U)}{\log U}\longrightarrow\kappa_\theta
=\tfrac12\operatorname{tr}(A_\theta\Sigma_\theta).
\end{equation}
Constants may depend on $\delta$; no uniform limit as $\delta\downarrow0$ is claimed.
\end{corollary}
\begin{proof}
Let
\[
u_k=u_0+k\delta,
\qquad \delta>0.
\]
By assumption,
\[
e_k
=
\|\widehat\theta_k-\theta\|_{L^4(\Pp_\theta)}
\le
C u_k^{-1/2},
\]
and
\[
d_k
=
\|\widehat\theta_k-\widehat\theta_{k-1}\|_{L^4(\Pp_\theta)}
\le
C_\delta u_{k-1}^{-1},
\]
where the constant may depend on $\delta$.

Since $u_{k-1}$ and $u_k$ are comparable for fixed $\delta$ and
$u_0>0$,
\[
e_k+e_{k-1}
\le
C_1 u_k^{-1/2},
\qquad
d_k
\le
C_2 u_k^{-1}.
\]
Hence
\[
(e_k+e_{k-1})d_k
\le
C_3 u_k^{-3/2}.
\]
Because $u_k=u_0+k\delta$,
\[
\sum_{k\ge1}u_k^{-3/2}<\infty.
\]
Therefore
\[
\sum_{k\ge1}(e_k+e_{k-1})d_k<\infty.
\]
Theorem~3.7 then gives
\[
\Reg_\theta(U)
=
u_0R_\theta^*
+
S_\theta(U)
+
O(1),
\]
with a remainder uniformly bounded in $U$.

We next bound $S_\theta(U)$. For every complete block,
\[
\ell_k=\delta,
\]
while the last block, if incomplete, has length at most $\delta$.
By the quadratic-loss bound,
\[
\E_\theta
\Lambda_\theta(\widehat\theta_k)
\le
L\E_\theta
\|\widehat\theta_k-\theta\|^2
\le
L e_k^2
\le
C u_k^{-1}.
\]
Consequently,
\begin{align*}
S_\theta(U)
&=
\sum_{k<K}
\ell_k
\E_\theta
\Lambda_\theta(\widehat\theta_k)
\\
&\le
C\sum_{k<K}\frac{\ell_k}{u_k}
\\
&\le
C\delta
\sum_{k<K}\frac{1}{u_0+k\delta}.
\end{align*}
The last sum is harmonic on the time scale $u_k$. More precisely,
\[
\delta
\sum_{k<K}\frac{1}{u_k}
=
\log U+O(1).
\]
For example, this follows from the integral comparison
\[
\int_{u_0}^{u_K}\frac{du}{u}
\le
\delta\sum_{k<K}\frac{1}{u_k}
\le
\frac{\delta}{u_0}
+
\int_{u_0}^{u_K}\frac{du}{u},
\]
together with $u_K=U+O(1)$. Therefore
\[
S_\theta(U)=O(\log U),
\]
and hence
\[
\Reg_\theta(U)=O(\log U).
\]

Now suppose that $\theta$ is an interior parameter and that the CLT
and uniform-integrability hypotheses of Theorem~3.4 hold. The local
quadratic-loss calculation in that theorem gives
\[
u\,\E_\theta
\Lambda_\theta(\widehat\theta(u))
\longrightarrow
\kappa_\theta
=
\frac12\tr(A_\theta\Sigma_\theta).
\]
Thus, at the update times,
\[
\E_\theta
\Lambda_\theta(\widehat\theta_k)
=
\frac{\kappa_\theta+o(1)}{u_k}.
\]

For the complete blocks,
\[
\ell_k
\E_\theta
\Lambda_\theta(\widehat\theta_k)
=
\delta
\frac{\kappa_\theta+o(1)}{u_k}.
\]
Hence
\begin{align*}
S_\theta(U)
&=
\kappa_\theta
\delta
\sum_{k<K}\frac{1}{u_k}
+
\delta
\sum_{k<K}\frac{o(1)}{u_k}
+
o(1).
\end{align*}
The final $o(1)$ term accounts for the possibly incomplete last
block: its length is at most $\delta$, while
\[
\E_\theta
\Lambda_\theta(\widehat\theta_{K-1})
=
O(u_{K-1}^{-1}).
\]

We already know that
\[
\delta\sum_{k<K}\frac{1}{u_k}
=
\log U+O(1).
\]
Moreover,
\[
\delta
\sum_{k<K}\frac{o(1)}{u_k}
=
o(\log U).
\]
Indeed, if $a_k\to0$, then
\[
\frac{
\sum_{k<K} a_k/u_k
}{
\sum_{k<K}1/u_k
}
\longrightarrow0
\]
by the weighted Ces\`aro argument. Therefore
\[
S_\theta(U)
=
\kappa_\theta\log U
+
o(\log U).
\]

Finally,
\[
\Reg_\theta(U)
=
u_0R_\theta^*
+
S_\theta(U)
+
O(1),
\]
and both $u_0R_\theta^*$ and the second-order corrector remainder are
bounded independently of $U$. Dividing by $\log U$ gives
\[
\frac{\Reg_\theta(U)}{\log U}
\longrightarrow
\kappa_\theta
=
\frac12\tr(A_\theta\Sigma_\theta).
\]
The constants in the bounds above may depend on the fixed refresh
interval $\delta$; the argument does not give a bound uniform as
$\delta\downarrow0$.
\end{proof}

A refresh recomputes the parameter and band without necessarily trading. Price observations and boundary execution remain continuous; the fixed interval concerns only parameter decisions.

\section{Verification for symmetric mean-reverting diffusions}\label{sec:diffusions}
\subsection{The diffusion model}
Consider the tradable spread
\begin{equation}\label{eq:general-diffusion}
\mathrm dY_u=b_\theta(Y_u)\mathrm du+\mathrm dB_u,\qquad Y_0=0.
\end{equation}
The volatility is normalized here; Section~\ref{sec:clock} returns to calendar time.

\begin{assumption}[Symmetry, stability, and parameter regularity]\label{ass:diffusion}
The parameter set $\Theta\subset\R^d$ is compact and convex. On an open neighborhood of $\Theta$, the SDE~\eqref{eq:general-diffusion} has a unique nonexplosive strong solution. Each drift is odd, locally bounded, continuous away from zero, and satisfies $b_\theta(x)<0$ for $x>0$. Values at zero are immaterial and are set to zero. There are constants $B,\beta_0,r_0>0$, independent of $\theta$, such that
\begin{equation}\label{eq:drift-bounds}
|b_\theta(x)|\le B(1+|x|),\qquad
b_\theta(x)\le-\beta_0\quad(x\ge r_0).
\end{equation}
The drifts are uniformly bounded on compact spatial intervals. Define
\begin{equation}\label{eq:speed-weight}
w_\theta(x)=\exp\left(2\int_0^x b_\theta(z)\dd z\right),\qquad
\Znorm_\theta=\int_\R w_\theta(x)\dd x.
\end{equation}
The map $\theta\mapsto w_\theta(x)$ is twice continuously differentiable. Its derivatives through order two are locally uniformly bounded in $x$ and dominated on $\R$ by integrable functions, uniformly on the parameter neighborhood. On every compact subset of the parameter neighborhood times $(0,\infty)$, the drift is jointly twice continuously differentiable in parameter and space; these derivatives are locally uniformly bounded. The transaction cost $c>0$ is fixed.
\end{assumption}

The sign drift $b_\theta(x)=-\theta\sgn(x)$ and the OU drift $b_\theta(x)=-\theta x$ satisfy these conditions for $\Theta=[\lo,\hi]\Subset(0,\infty)$. A drift discontinuity at zero is allowed.

The stationary density is $p_\theta=w_\theta/\Znorm_\theta$. The tail condition gives a uniform exponential moment bound for the zero-start process. In particular,
\begin{equation}\label{eq:uniform-moment}
\sup_{\theta\in\Theta,u\ge0}\E_\theta(1+|Y_u|)^m<\infty
\quad\text{for every fixed }m>0.
\end{equation}
An exponential Lyapunov proof, including the tail bounds used later, is given in Appendix~\ref{app:analytic}. We use $\Wgt(x)=1+|x|$.

\subsection{Integral formulas for rates and correctors}
For a fixed symmetric band $h>c$, a position $q=+1$ reverses when $Y$ reaches $+h$, and $q=-1$ reverses when $Y$ reaches $-h$. Thus the signed state $qY$ remains below $h$ between switches. Put
\begin{align}
J_\theta(h)&=\int_0^h\frac{\dd z}{w_\theta(z)},\label{eq:J}\\
D_\theta(x)&=\frac{2}{w_\theta(x)}\int_{-\infty}^x w_\theta(z)\dd z,
\qquad I_\theta(x)=\int_0^xD_\theta(z)\dd z.\label{eq:DI}
\end{align}
The true-parameter functions are used in the analysis, not in the trading decisions.

\begin{theorem}[Frozen bands and their optimal parameterization]\label{thm:diffusion-corrector}
Under Assumption~\ref{ass:diffusion}, the long-run net-profit rate of a fixed band is
\begin{equation}\label{eq:general-rate}
R_\theta(h;c)=\frac{h-c}{\Znorm_\theta J_\theta(h)}.
\end{equation}
On continuation states $qx\le h$, a corrector is
\begin{equation}\label{eq:integral-corrector}
V_{\theta,h}(x,q)=R_\theta(h;c)I_\theta(qx)-qx.
\end{equation}
For each compact interval $\mathcal H\Subset(c,\infty)$, this corrector has uniformly bounded spatial derivative and at most linear growth, uniformly in $(\theta,h)\in\Theta\times\mathcal H$. It gives the frozen identity~\eqref{eq:frozen} with internal switching costs and a square-integrable martingale.

There is a unique maximizer $h_\theta^*>c$ of~\eqref{eq:general-rate}. It is characterized by
\begin{equation}\label{eq:general-optimum}
J_\theta(h_\theta^*)=(h_\theta^*-c)J_\theta'(h_\theta^*)
=\frac{h_\theta^*-c}{w_\theta(h_\theta^*)}.
\end{equation}
The map $\theta\mapsto h_\theta^*$ is twice continuously differentiable on a neighborhood of $\Theta$, its image is contained in a compact interval $\mathcal H\Subset(c,\infty)$, and
\begin{equation}\label{eq:optimal-density}
R_\theta^*:=R_\theta(h_\theta^*;c)=p_\theta(h_\theta^*).
\end{equation}
The family indexed by estimates, $\eta\mapsto H^{h_\eta^*}$, satisfies the uniform quadratic-loss condition~\eqref{eq:quadratic}.
\end{theorem}

A proof is given in Appendix~\ref{app:analytic}.
It uses
\[
D_\theta' = 2-2b_\theta D_\theta
\]
and the symmetry identity
\begin{equation}\label{eq:D-symmetry}
D_\theta(x)+D_\theta(-x)=\frac{2\Znorm_\theta}{w_\theta(x)}.
\end{equation}
The finite-horizon identity proves the rate formula. With entry and liquidation included, it also gives
\begin{equation}\label{eq:fixed-finite}
\left|\E_{\theta,x,q}\Pi_s^{h,c}-sR_\theta(h;c)\right|
\le C(1+|x|)+C\E_{\theta,x}|Y_s|.
\end{equation}
For the zero-start process and its deterministic block endpoints, the state moments make this correction bounded in expectation.

\begin{proposition}[Reset-compatible extension]\label{prop:extension}
Define, for all $x\in\R$ and $q\in\{-1,1\}$,
\begin{equation}\label{eq:extension}
\overline V_{\theta,h}(x,q)=
\begin{cases}
R_\theta(h;c)I_\theta(qx)-qx,&qx\le h,\\
R_\theta(h;c)I_\theta(-qx)+qx-2c,&qx>h.
\end{cases}
\end{equation}
For $h=h_\eta^*$ this family satisfies~\eqref{eq:lipschitz} with weight $1+|x|$. At an update, retain the old position when $qx<h_\eta^*$ and reverse it otherwise. This minimal-reset rule satisfies~\eqref{eq:reset-compatibility} with the actual cost $2c$ for a reversal and zero otherwise. Consequently, the reset-compatibility and first-order stability requirements of Section 3 are satisfied.
\end{proposition}
\begin{proof}
We first verify that the extension is well defined and compatible
with the reset rule. Fix $(\theta,h)$ and a state $(x,q)$.

On the continuation side $qx\le h$, the first branch in \eqref{eq:extension} is
exactly the frozen-band corrector in \eqref{eq:integral-corrector}. At the switching boundary
$qx=h$, the switch-matching condition for the frozen band gives
\[
V_{\theta,h}(x,-q)-V_{\theta,h}(x,q)=2c.
\]
Using \eqref{eq:integral-corrector} on both sides, this is equivalent to
\[
R_\theta(h;c)I_\theta(-h)+h-2c
=
R_\theta(h;c)I_\theta(h)-h.
\]
Hence the two branches in \eqref{eq:extension} agree at $qx=h$. In particular, the
extension is continuous across the moving interface.

Now consider a policy update. If $qx<h$, the incoming position is
retained. The reset cost is zero, and therefore
\[
\overline V_{\theta,h}(x,q)
=
V_{\theta,h}(x,q),
\]
so the reset-compatibility identity \eqref{eq:reset-compatibility} is immediate.

If $qx>h$, the incoming position is outside the continuation region
of the new band and is reversed from $q$ to $-q$. Since
\[
(-q)x=-qx<h,
\]
the reversed position is admissible for the new band. Its corrector is
\[
V_{\theta,h}(x,-q)
=
R_\theta(h;c)I_\theta(-qx)+qx.
\]
A reversal changes the inventory by two units and therefore costs
$2c$. Consequently,
\[
V_{\theta,h}(x,-q)-2c
=
R_\theta(h;c)I_\theta(-qx)+qx-2c
=
\overline V_{\theta,h}(x,q),
\]
which is precisely \eqref{eq:reset-compatibility}. At $qx=h$, the convention that a boundary
hit triggers the reversal gives the same identity by the
switch-matching calculation above. Thus the stated minimal-reset rule
is reset compatible with the actual transaction cost.

It remains to prove the stability bound \eqref{eq:lipschitz}. Fix the true parameter
$\theta$, the state $(x,q)$, and regard
\[
h\longmapsto \overline V_{\theta,h}(x,q)
\]
as a function of the band width. Away from the interface $h=qx$,
differentiating \eqref{eq:extension} gives
\[
\partial_h\overline V_{\theta,h}(x,q)
=
\begin{cases}
\partial_hR_\theta(h;c)\,I_\theta(qx),
& qx<h,\\[3pt]
\partial_hR_\theta(h;c)\,I_\theta(-qx),
& qx>h.
\end{cases}
\]
The family of informed bands lies in the common compact interval
$\mathcal H\Subset(c,\infty)$. On
$\Theta\times\mathcal H$, the derivative
$\partial_hR_\theta(h;c)$ is uniformly bounded. Moreover, the
arguments of $I_\theta$ appearing above are either in a fixed compact
interval or in the negative half-line, and the bounds established in
Theorem~4.2 imply
\[
|I_\theta(qx)|+|I_\theta(-qx)|
\le
C(1+|x|)
\]
on the respective branches. Hence
\[
\left|
\partial_h\overline V_{\theta,h}(x,q)
\right|
\le
C(1+|x|)
\]
whenever $h\ne qx$, uniformly in
$\theta\in\Theta$ and $h\in\mathcal H$.

Because the two branches agree at $h=qx$, the map
$h\mapsto\overline V_{\theta,h}(x,q)$ is continuous and piecewise
absolutely continuous. Therefore the derivative bound can be
integrated even when the interval between two band widths crosses the
moving interface. For any $h,g\in\mathcal H$,
\[
\left|
\overline V_{\theta,h}(x,q)
-
\overline V_{\theta,g}(x,q)
\right|
\le
C(1+|x|)|h-g|.
\]

Finally, Theorem~4.2 gives that
$\eta\mapsto h_\eta^*$ is continuously differentiable on a
neighborhood of the compact parameter set $\Theta$, and hence is
Lipschitz there. Thus
\[
|h_\eta^*-h_\xi^*|
\le C\|\eta-\xi\|,
\]
and consequently
\[
\left|
\overline V_{\theta,h_\eta^*}(x,q)
-
\overline V_{\theta,h_\xi^*}(x,q)
\right|
\le
C(1+|x|)\|\eta-\xi\|.
\]
This is \eqref{eq:lipschitz} with weight $W(x)=1+|x|$.
\end{proof}
The preceding proposition gives the first-order stability needed for
Theorem~3.2. At the informed band, the corrector has an additional
stationarity property, which yields the second-order stability needed
for fixed-interval updates.
\begin{proposition}[Stationarity across the moving boundary]\label{prop:stationary-band}
The normalized extensions~\eqref{eq:extension}, with $h=h_\eta^*$, satisfy Assumption~\ref{ass:stationary}, uniformly on $\Theta$, with weight $1+|x|$.
\end{proposition}
\begin{proof}
Fix the true $\theta$ and let $h,g\in\mathcal H$, where $\mathcal H$ is a common compact interval containing all informed bands. On each branch at fixed $(x,q)$,
\[
\partial_h\overline V_{\theta,h}(x,q)=\partial_hR_\theta(h;c)\,I_\theta(\pm qx).
\]
The sign selects the appropriate branch of~\eqref{eq:extension}. The argument of $I_\theta$ is either in a compact interval or in the negative half-line, so its magnitude is at most $C(1+|x|)$. Since $\partial_hR_\theta(h_\theta^*;c)=0$ and $\partial_{hh}R_\theta$ is uniformly bounded,
\[
|\partial_h\overline V_{\theta,h}(x,q)|\le C(1+|x|)|h-h_\theta^*|.
\]
The extension is continuous at $h=qx$. It is piecewise absolutely continuous as a function of $h$, and hence the branch bound can be integrated even when $[g,h]$ crosses that moving interface. Thus
\[
|\overline V_{\theta,h}-\overline V_{\theta,g}|
\le C(1+|x|)(|h-h_\theta^*|+|g-h_\theta^*|)|h-g|.
\]
Substitute $h=h_\eta^*$ and $g=h_\xi^*$ and use the uniform Lipschitz property of the optimal-band map. This proves~\eqref{eq:second-order-corrector}. The normalization $V_{\theta,h}(0,q)=0$ is held fixed throughout.
\end{proof}

\begin{remark}[Small-cost scale]
Suppose, for a fixed parameter, $b_\theta(x)\sim-a_\theta x^\beta$ as $x\downarrow0$, where $a_\theta>0$ and $\beta\ge0$. Expansion of~\eqref{eq:general-optimum} gives
\begin{equation}\label{eq:small-cost-general}
h_\theta^*(c)\sim\left(\frac{(\beta+2)c}{2a_\theta}\right)^{1/(\beta+2)}
\quad(c\downarrow0).
\end{equation}
The sign drift has $\beta=0$ and a square-root scale; the OU drift has $\beta=1$ and a cube-root scale. None of the uniform regret constants here is asserted to remain bounded as $c\downarrow0$.
\end{remark}

\subsection{The informed value}
We now verify Assumption~\ref{ass:benchmark} over the full class $\mathcal A_U$, including intermediate positions and continuous finite-variation trading.

\begin{theorem}[Exact deficit identity and informed-value certificate]\label{thm:global}
Under Assumption~\ref{ass:diffusion}, write $h=h_\theta^*$ and use~\eqref{eq:extension} at that band. Define
\begin{equation}\label{eq:affine-potential}
\mathcal V_\theta(x,a)=\frac{1+a}{2}\overline V_{\theta,+}(x)
 +\frac{1-a}{2}\overline V_{\theta,-}(x),\qquad |a|\le1,
\end{equation}
and $z_\theta(x)=\partial_a\mathcal V_\theta(x,a)$. Then $|z_\theta|\le c$. Let
\begin{align}
\Cert_\theta(U)&=UR_\theta^*+\mathcal V_\theta(0,0)
 -\E_\theta\mathcal V_\theta(Y_U,0),\label{eq:certificate-B}\\
\ell_\theta(x,a)&=|b_\theta(x)|(1+a\sgn x)\ind_{\{|x|>h\}}.\label{eq:running-deficit}
\end{align}
For $H\in\mathcal A_U$, write $\mathrm dH=\mathrm dH^+-\mathrm dH^-$ for its Jordan decomposition, including entry from zero and compulsory liquidation to zero. The nonnegative deficit
\begin{align}
\Defect_\theta(U;H)={}&\int_0^U\ell_\theta(Y_u,H_{u-})\dd u\nonumber\\
&+\int_{[0,U]}(c-z_\theta(Y_u))\,\mathrm dH_u^+
 +\int_{[0,U]}(c+z_\theta(Y_u))\,\mathrm dH_u^-
\label{eq:deficit-functional}
\end{align}
is integrable and satisfies the exact identity
\begin{equation}\label{eq:exact-deficit-identity}
\E_\theta\Pi_U(H)=\Cert_\theta(U)-\E_\theta\Defect_\theta(U;H).
\end{equation}
In particular, every admissible strategy satisfies
\begin{equation}\label{eq:verification-bound}
\E_\theta\Pi_U(H)\le\Cert_\theta(U).
\end{equation}
For every deterministic $U>0$, the informed fixed band $H^{\rm band}$ gives
\begin{align}
\max\{0,\Cert_\theta(U)-3c\}&\le\Value_\theta(U)\le\Cert_\theta(U),\label{eq:three-c-certificate}\\
0\le\Value_\theta(U)-\E_\theta\Pi_U(H^{\rm band})&\le3c.\label{eq:band-three-c}
\end{align}
Moreover, uniformly over $\theta$ and $U\ge0$,
\begin{equation}\label{eq:value-O1}
|\Value_\theta(U)-UR_\theta^*|\le C.
\end{equation}
Thus Assumption~\ref{ass:benchmark} holds for the entire capped finite-variation class, not merely for fixed bands.
\end{theorem}

A complete proof is given in Appendix~B.
Smooth fit yields global $C^1$ potentials with bounded spatial derivatives and
\begin{equation}\label{eq:verification-conditions}
|\partial_a\mathcal V_\theta|\le c,\qquad
\mathcal A_\theta\mathcal V_\theta(x,a)+a b_\theta(x)
=R_\theta^*-\ell_\theta(x,a).
\end{equation}
It\^o's formula gives the deficit identity. For the informed band, running and internal trading deficits vanish; entry contributes $c$, and liquidation contributes $c+q_{U-}z_\theta(Y_U)\in[0,2c]$. The resulting $[c,3c]$ bound proves the certificate. Details are in Appendix~\ref{app:verification}.

The certificate is centered on the corrected benchmark $\Cert_\theta(U)$, not on $UR_\theta^*$.

For any specified uninformed trader,~\eqref{eq:exact-deficit-identity} also gives
\begin{align}
\Reg_\theta(U)&=\E_\theta\Defect_\theta(U;\widehat H)
 -\inf_{H\in\mathcal A_U}\E_\theta\Defect_\theta(U;H),\label{eq:regret-deficit}\\
\max\{0,\E_\theta\Defect_\theta(U;\widehat H)-3c\}
&\le\Reg_\theta(U)\le\E_\theta\Defect_\theta(U;\widehat H).\label{eq:regret-certificate}
\end{align}

\begin{corollary}[Trading-regret guarantees for the diffusion class]\label{cor:full-regret}
For a minimal-reset uninformed trader in the verified diffusion class, the trading regret in~\eqref{eq:genuine-regret} satisfies
\begin{equation}\label{eq:regret-verified-gap}
\Reg_\theta(U)\ge0,\qquad
|\Reg_\theta(U)-\Gap_\theta(U)|\le C_F.
\end{equation}
If its estimation risk is uniformly $O(u^{-1})$ and it uses geometric epochs, then
\begin{equation}\label{eq:diffusion-regret-bound}
0\le\Reg_\theta(U)\le C\left[1+\log\left(1+\frac U{u_0}\right)\right]
\quad\text{uniformly in }\theta\in\Theta.
\end{equation}
Whenever the estimator and schedule satisfy the hypotheses of Theorem~\ref{thm:sharp}, the leading constants in~\eqref{eq:geometric-constant}--\eqref{eq:polynomial-constant} hold for this same regret.
\end{corollary}
\begin{proof}
Theorem~\ref{thm:global} verifies Assumption~\ref{ass:benchmark}. The conclusions follow from~\eqref{eq:regret-gap-identity}, Corollary~\ref{cor:rates}, and Theorem~\ref{thm:sharp}.
\end{proof}

\section{Statistical examples and fixed-interval learning}\label{sec:examples}
We check the statistical hypotheses for two estimators: a local-time score for sign drift and an occupation average for OU drift.

\subsection{A common local-time representation}
For a drift of the form $b_\theta=-\theta f$, with known odd $f$ of locally bounded variation, let $F(x)=\int_0^xf(z)\dd z$. The generalized It\^o--Tanaka formula gives the observable quantities
\begin{align}
N_u:=-\int_0^u f(Y_s)\dd Y_s
 &=\frac12\int_\R L_u^a(Y)\dd f(a)-F(Y_u)+F(Y_0),\label{eq:general-local-score}\\
A_u^{\rm info}:=\int_0^u f(Y_s)^2\dd s
 &=\int_\R f(a)^2L_u^a(Y)\dd a.\label{eq:general-local-information}
\end{align}
Whenever the associated Girsanov likelihood is valid, its parameter-dependent part is $\theta N_u-\theta^2A_u^{\rm info}/2$. Also
$N_u=\theta A_u^{\rm info}-\int_0^u f(Y_s)\dd B_s$.
The random information clock does not generally give conditional Gaussianity of this martingale. The sign model below instead has deterministic information time. Our local-time convention is
\[
|Y_u|-|Y_0|=\int_0^u\sgn(Y_s)\dd Y_s+L_u^0(Y).
\]
The two examples use this representation differently: for sign drift the information clock is deterministic and yields an exact Gaussian score, whereas for OU we use the occupation statistic in \eqref{eq:general-local-information} directly.

\subsection{Sign drift: an exact Gaussian experiment}
Let
\begin{equation}\label{eq:sign-model}
\mathrm dY_u=-\theta\sgn(Y_u)\mathrm du+\mathrm dB_u,
\qquad\theta\in[\lo,\hi]\Subset(0,\infty).
\end{equation}
A nondegenerate diffusion spends zero Lebesgue time at zero. Tanaka's formula and L\'evy's characterization therefore yield
\begin{equation}\label{eq:sign-score}
Z_u=L_u^0(Y)-|Y_u|=-\int_0^u\sgn(Y_s)\dd Y_s
=\theta u+\widetilde B_u,
\end{equation}
where $\widetilde B$ is Brownian motion in the observation filtration. The bounded drift makes the finite-horizon Girsanov likelihood a true density. Thus
\begin{equation}\label{eq:sign-estimator}
\widehat\theta(u)=\Proj_{[\lo,\hi]}(Z_u/u),\qquad
\E_\theta|\widehat\theta(u)-\theta|^2\le u^{-1}
\end{equation}
is the constrained maximum-likelihood estimator in this symmetric threshold-diffusion experiment; see~\cite{lejay2020}.

Here $w_\theta(x)=e^{-2\theta|x|}$ and $\Znorm_\theta=1/\theta$. The formulas of Section~\ref{sec:diffusions} become
\begin{align}
R_\theta(h;c)&=\frac{2\theta^2(h-c)}{e^{2\theta h}-1},\label{eq:sign-rate}\\
1-e^{-2\theta h_\theta^*}&=2\theta(h_\theta^*-c),\qquad
R_\theta^*=\theta e^{-2\theta h_\theta^*}.\label{eq:sign-band}
\end{align}
At an interior parameter the asymptotic covariance in~\eqref{eq:clt-assumption} is $\Sigma_\theta=1$; Gaussian moments give uniform integrability. The local loss constant is
\begin{align}
\kappa_\theta^{\rm sign}
&=-\frac12\partial_{hh}R_\theta(h_\theta^*;c)(\partial_\theta h_\theta^*)^2,\label{eq:sign-kappa}\\
\partial_{hh}R_\theta(h_\theta^*;c)
&=-\frac{4\theta^3}{e^{2\theta h_\theta^*}-1},\qquad
\partial_\theta h_\theta^*
=\frac{c}{\theta(1-e^{-2\theta h_\theta^*})}-\frac{h_\theta^*}{\theta}.
\label{eq:sign-derivatives}
\end{align}
For $x=2\theta h_\theta^*>0$, the sign of $\partial_\theta h_\theta^*$ is the sign of $(x+1)e^{-x}-1<0$. Together with strict negative curvature, this gives $\kappa_\theta^{\rm sign}>0$.

\begin{proposition}[A sharper increment bound]\label{prop:increments}
For $0<s<t$,
\begin{equation}\label{eq:sign-increments}
\E_\theta|\widehat\theta(t)-\widehat\theta(s)|^2\le \frac1s-\frac1t.
\end{equation}
Consequently polynomial epochs $u_k=u_0(k+1)^p$ satisfy the summable-variation condition for every $p>1$ in this model, including $p=2$.
\end{proposition}
\begin{proof}
Let $\widetilde\theta(u)$ denote the unprojected estimator in
\eqref{eq:sign-estimator}. Since projection onto the fixed interval
$\Theta$ is nonexpansive,
\[
|\widehat\theta(t)-\widehat\theta(s)|
\le
|\widetilde\theta(t)-\widetilde\theta(s)|.
\]
By \eqref{eq:sign-score},
\[
\widetilde\theta(u)-\theta
=
\frac{\widetilde B_u}{u},
\]
up to the immaterial sign convention for the Brownian term. Hence
\[
\widetilde\theta(t)-\widetilde\theta(s)
=
\frac{\widetilde B_t}{t}
-
\frac{\widetilde B_s}{s}.
\]
This random variable is centered. Since
$\operatorname{Cov}(\widetilde B_s,\widetilde B_t)=s$ for $s<t$,
\begin{align*}
\E_\theta
\left|
\frac{\widetilde B_t}{t}
-
\frac{\widetilde B_s}{s}
\right|^2
&=
\frac{1}{t}
+
\frac{1}{s}
-
\frac{2s}{st}
\\
&=
\frac{1}{s}-\frac{1}{t}.
\end{align*}
Therefore
\[
\E_\theta
|\widehat\theta(t)-\widehat\theta(s)|^2
\le
\frac{1}{s}-\frac{1}{t},
\]
which proves the stated increment bound.

Now let
\[
u_k=u_0(k+1)^p.
\]
Then
\begin{align*}
\delta_k^2
&=
\E_\theta
|\widehat\theta(u_k)-\widehat\theta(u_{k-1})|^2
\\
&\le
\frac{1}{u_{k-1}}-\frac{1}{u_k}
\\
&=
\frac{1}{u_0}
\left(
k^{-p}-(k+1)^{-p}
\right).
\end{align*}
By the mean value theorem,
\[
k^{-p}-(k+1)^{-p}
=
O(k^{-p-1}),
\]
and hence
\[
\delta_k
=
O\!\left(k^{-(p+1)/2}\right).
\]
Thus
\[
\sum_{k\ge1}\delta_k<\infty
\]
whenever
\[
\frac{p+1}{2}>1,
\]
that is, whenever $p>1$.
\end{proof}

Combining the preceding statistical properties, Proposition~\ref{prop:increments}, and the regret results of Sections 3–4, at interior $\theta$,
\begin{equation}\label{eq:sign-final}
\frac{\Reg_\theta(U)}{\log U}\longrightarrow
\begin{cases}
\kappa_\theta^{\rm sign}(\rho-1)/\log\rho,&u_k=u_0\rho^k,\\
\kappa_\theta^{\rm sign},&u_k=u_0(k+1)^p,\ p>1.
\end{cases}
\end{equation}
At interval endpoints the constants are halved.

\subsection{Ornstein--Uhlenbeck drift}
Consider
\begin{equation}\label{eq:ou-model}
\mathrm dY_u=-\theta Y_u\mathrm du+\mathrm dB_u,
\qquad\theta\in[\lo,\hi]\Subset(0,\infty).
\end{equation}
Now $w_\theta(x)=e^{-\theta x^2}$ and $\Znorm_\theta=\sqrt{\pi/\theta}$. In particular,
\begin{align}
R_\theta(h;c)&=\sqrt{\frac\theta\pi}
\frac{h-c}{\int_0^h e^{\theta z^2}\dd z},\label{eq:ou-rate}\\
\int_0^{h_\theta^*}e^{\theta z^2}\dd z
&=(h_\theta^*-c)e^{\theta(h_\theta^*)^2},\qquad
R_\theta^*=\sqrt{\frac\theta\pi}e^{-\theta(h_\theta^*)^2}.
\label{eq:ou-band}
\end{align}
For estimation, use the occupation average
\begin{equation}\label{eq:ou-estimator}
A_u=\frac1u\int_0^uY_s^2\dd s,
\quad a_-=(2\hi)^{-1},\quad a_+=(2\lo)^{-1},
\quad \widehat\theta(u)=\frac1{2\Proj_{[a_-,a_+]}(A_u)}.
\end{equation}
Occupation density gives $uA_u=\int_\R a^2L_u^a(Y)\dd a$; the implementation uses the equivalent time integral.

\begin{proposition}[OU estimation risk and asymptotic variance]\label{prop:ou-risk}
For the zero-start OU process, uniformly over $\theta\in[\lo,\hi]$,
\begin{equation}\label{eq:ou-risk}
\E_\theta|\widehat\theta(u)-\theta|^2
\le4\hi^4\left(\frac1{2\lo^3u}+\frac1{16\lo^4u^2}\right).
\end{equation}
For an interior parameter,
\begin{equation}\label{eq:ou-clt}
\sqrt u(\widehat\theta(u)-\theta)\Rightarrow N(0,2\theta),
\end{equation}
and the squared scaled errors are uniformly integrable for $u\ge u_0>0$.
\end{proposition}
A proof is given in Appendix~\ref{app:ou}. It derives the risk bound by Gaussian covariance identities and the CLT by an It\^o martingale representation. Truncation avoids inverse-moment estimates for the information denominator.

The leading constant is therefore
\begin{equation}\label{eq:ou-kappa}
\kappa_\theta^{\rm OU}
=-\theta\partial_{hh}R_\theta(h_\theta^*;c)(\partial_\theta h_\theta^*)^2,
\end{equation}
The required band derivatives are
\begin{equation}\label{eq:ou-derivatives}
\partial_{hh}R_\theta(h_\theta^*;c)
=-\frac{2\theta h_\theta^* R_\theta^*}{h_\theta^*-c},
\qquad
\partial_\theta h_\theta^*
=\frac{c}{4\theta^2h_\theta^*(h_\theta^*-c)}-\frac{h_\theta^*}{2\theta}.
\end{equation}
Theorem~\ref{thm:sharp} applies with $\kappa_\theta^{\rm OU}$. For polynomial epochs, $p>2$ is sufficient by~\eqref{eq:ou-risk}; the endpoint constants are again halved.

\subsection{Fixed-interval refreshes in both examples}
\begin{proposition}[Fourth-moment increment bounds]\label{prop:fourth-increments}
For either estimator above, fix $\delta,u_0>0$. Uniformly on $\Theta=[\lo,\hi]$,
\[
\|\widehat\theta(u)-\theta\|_4\le C u^{-1/2},\qquad
\|\widehat\theta(u+\delta)-\widehat\theta(u)\|_4\le C_\delta/u
\quad (u\ge u_0).
\]
Thus~\eqref{eq:fixed-refresh-moments} holds for sign drift and OU drift.
\end{proposition}
\begin{proof}
For the sign estimator, projection is nonexpansive and the raw score is Gaussian. Consequently
\[
\|\widehat\theta(u)-\theta\|_4\le3^{1/4}u^{-1/2},\qquad
\|\widehat\theta(t)-\widehat\theta(s)\|_4
\le3^{1/4}(s^{-1}-t^{-1})^{1/2}.
\]
With $t=s+\delta$, the latter is at most $3^{1/4}\sqrt\delta/s$.

For OU, the fourth-moment argument in Appendix~\ref{app:ou} gives the error bound. Let $T(a)=[2\Proj_{[a_-,a_+]}(a)]^{-1}$, which is globally Lipschitz with constant $2\hi^2$. With the raw occupation average $A_s$ from~\eqref{eq:ou-estimator},
\[
A_t-A_s=\frac1t\int_s^tY_v^2\dd v-\frac{t-s}{t}A_s.
\]
Uniform eighth moments of the OU process imply $\sup_v\|Y_v^2\|_4\le C$ and $\sup_s\|A_s\|_4\le C$. Minkowski's inequality gives
$\|A_t-A_s\|_4\le2C(t-s)/t$. Composing with $T$ proves the increment bound when $t-s=\delta$.
\end{proof}

\begin{corollary}[Fixed-refresh trading regret]\label{cor:examples-fixed}
In either statistical example, use minimal resets and parameter updates $u_k=u_0+k\delta$, with $u_0,\delta>0$ fixed. At every interior $\theta$,
\begin{equation}\label{eq:fixed-example-result}
\Reg_\theta(U)=u_0R_\theta^*+S_\theta(U)+O(1),\qquad
\frac{\Reg_\theta(U)}{\log U}\longrightarrow
\begin{cases}
\kappa_\theta^{\rm sign},&\text{sign drift},\\
\kappa_\theta^{\rm OU},&\text{OU drift}.
\end{cases}
\end{equation}
The $O(\log U)$ bound is uniform on $\Theta$. At interval endpoints, the constants in the limits are halved.
\end{corollary}
\begin{proof}
Combine Proposition~\ref{prop:stationary-band}, Theorem~\ref{thm:global}, Proposition~\ref{prop:fourth-increments}, and Corollary~\ref{cor:fixed-refresh}. The CLTs and uniform integrability were verified above. Endpoint projection changes the limiting second moment by one half, without affecting the fourth-moment bounds.
\end{proof}

Fixed refreshes have the same leading coefficient as polynomial refreshes, whereas dyadic refreshes multiply it by $1/\log2$. This concerns continuous observations and boundary execution.

\section{Variance clocks and deterministic calendar horizons}\label{sec:clock}
Suppose the tradable calendar-time spread follows
\begin{equation}\label{eq:calendar}
\mathrm dX_t=b_\theta(X_t)\mathrm dQ_t+\mathrm dM_t,
\quad M_t=\int_0^tv_s\dd W_s,\quad
Q_t=[X]_t=\int_0^tv_s^2\dd s,
\end{equation}
with adapted volatility $0<\underline v\le v_t\le\overline v<\infty$, unaffected by positions. Its law may depend on $\theta$. The drift proportionality to $\mathrm dQ_t$ is a structural assumption.

For $\tau_u=\inf\{t:Q_t\ge u\}$ and $Y_u=X_{\tau_u}$, the Dambis--Dubins--Schwarz theorem gives~\eqref{eq:general-diffusion} in $\mathcal G_u=\mathcal F_{\tau_u}$. Standard time-change and occupation identities are
\begin{equation}\label{eq:time-change}
L_t^a(X)=L_{Q_t}^a(Y),\qquad
\int_\R L_t^a(X)\dd a=Q_t.
\end{equation}
All variance-horizon results apply exactly at the calendar stopping time $\tau_U$ by using the holding $H_{Q_t}$. No independence of the clock and the Brownian motion is assumed. In the sign model the estimator becomes
\begin{equation}\label{eq:calendar-score}
\widehat\theta(Q_t)=\Proj_\Theta\left(
\frac{L_t^0(X)-|X_t|}{[X]_t}\right).
\end{equation}
Its exact Gaussian description is used at deterministic variance epochs, not conditional on the random value $Q_t$.

At a fixed calendar horizon $T$, use the analogous informed value and regret,
\begin{equation}\label{eq:calendar-regret-definition}
\begin{aligned}
\Value_\theta^{\rm cal}(T)&:=\sup_{H\in\mathcal A_T^{\rm cal}}
\E_\theta\Pi_T^{\rm cal}(H),\\
\Reg_\theta^{\rm cal}(T)&:=\Value_\theta^{\rm cal}(T)
-\E_\theta\Pi_T^{\rm cal}(\widehat H)\ge0.
\end{aligned}
\end{equation}
The calendar-time comparator uses the same observations, costs, and capped finite-variation class as the uninformed trader.

\begin{proposition}[Trading regret at a calendar horizon]\label{prop:calendar}
Under Assumption~\ref{ass:diffusion} and~\eqref{eq:calendar}, use a minimal-reset policy with geometric variance epochs and an estimator with uniform risk $O(u^{-1})$. For fixed calendar horizon $T$, let $\Pi_T^{\rm cal}$ include all calendar-time transaction costs. Then
\begin{equation}\label{eq:calendar-gap}
\sup_{\theta\in\Theta}
\left|R_\theta^*\E_\theta Q_T-\E_\theta\Pi_T^{\rm cal}\right|
\le C[1+\log(1+T)].
\end{equation}
Moreover,
\begin{align}
\bigl|\Value_\theta^{\rm cal}(T)-R_\theta^*\E_\theta Q_T\bigr|
&\le C[1+\log(1+T)],\label{eq:calendar-value-bound}\\
0\le\Reg_\theta^{\rm cal}(T)&\le C'[1+\log(1+T)].\label{eq:calendar-regret-bound}
\end{align}
Equation~\eqref{eq:calendar-gap} is an auxiliary signed-gap estimate;~\eqref{eq:calendar-regret-bound} is the trading-regret conclusion.
\end{proposition}

A proof is given in Appendix D. The main additional issue at a deterministic calendar horizon is that the terminal variance time \(Q_T\) is a bounded stopping time in the variance-time filtration. The appendix controls the resulting endpoint potential, including

$$
E_\theta |Y_{Q_T}|=O(\log(1+T)),
$$

by an exponential Lyapunov argument and then applies the stopped variance-time identities to both the uninformed strategy and the full-information benchmark. This yields the calendar-time order in \eqref{eq:calendar-gap}–\eqref{eq:calendar-regret-bound}, but not a leading constant.


\section{Numerical experiments}\label{sec:numerics}
The simulations compare uninformed strategies with a sampled informed fixed band. These comparisons estimate fixed-band profit gaps, not the finite-horizon regret. For OU, we also use Theorem~\ref{thm:global} to bound the regret of a specified grid policy. All data are synthetic.

The paired fixed-band statistic is
\begin{equation}\label{eq:sampled-band-gap}
\widehat\Delta_{\rm band}^{\Delta}(U)
:=\frac1n\sum_{i=1}^n\left[
\Pi_U^{\Delta,i}(H_\theta^{\rm band})-
\Pi_U^{\Delta,i}(\widehat H)\right],
\end{equation}
where $\Delta$ is the observation/execution mesh and $i$ indexes common simulated paths.

The continuous-time informed band is within $3c$ of the informed optimum. Applying that comparison to sampled bands would require an execution-error analysis; it is not assumed here.

\subsection{Design and exact-model quantities}
Each model uses $2{,}048$ independent paths with $\theta=1$, $c=0.05$, $\Theta=[0.5,2]$, $u_0=1$, $\Delta=1/512$, and horizons up to $256$. Policies within each replication share the price path. Sign drift is simulated by Euler steps with $\sgn_+(0)=1$; OU uses exact Gaussian transitions and a trapezoidal approximation of its occupation integral. Trades occur at observed prices.

The four policies are the informed fixed band, dyadic uninformed traders with forced and minimal resets, and a polynomial minimal-reset uninformed trader. The polynomial exponent is $p=2$ for sign drift and $p=3$ for OU. The dyadic uninformed traders differ only in reset rules. Every decision uses current and past observations, and all entry, reversal, reset, and liquidation costs are charged.

\begin{table}[htbp]\centering\small
\caption{Analytic quantities at $\theta=1$, $c=0.05$. The last two columns are continuous-time regret coefficients for minimal-reset uninformed traders.}
\label{tab:constants}\renewcommand{\arraystretch}{1.15}
\begin{tabular}{@{}lrrrr@{}}\toprule
Model & $h^*$ & $R^*$ & $\kappa$ (polynomial) & $\kappa/\log2$ (dyadic)\\\midrule
Sign drift & 0.241592 & 0.616817 & 0.039742 & 0.057336 \\
OU drift & 0.432179 & 0.468067 & 0.020870 & 0.030110 \\
\bottomrule\end{tabular}\end{table}

Table~\ref{tab:constants} reports the constants calculated from the closed-form derivatives. A separate numerical check of the exact sign-score distribution gives
\[u\E_1\Loss_1(\widehat\theta(u))=0.041558,\ 0.040175,\ 0.039769\quad\text{at }u=64,256,4096,\]
approaching $\kappa_1^{\rm sign}=0.03974224$. These values come from one-dimensional Gaussian integration.

Implementation details, event ordering, and reproducibility information are
given in Appendix~\ref{app:numerics}.

\subsection{Fixed-band profit gaps and reset costs}
\begin{table}[htbp]\centering\small
\caption{Grid-policy comparisons at $U=256$; Monte Carlo standard errors in parentheses. Rates are per variance-time unit; gaps are cumulative fixed-band differences~\eqref{eq:sampled-band-gap}. Update units include entry but exclude boundary reversals and liquidation.}
\label{tab:simulation}\renewcommand{\arraystretch}{1.14}\setlength{\tabcolsep}{4pt}
\begin{tabular}{@{}llrrr@{}}\toprule
Model & Policy & Net rate & Fixed-band gap & Update units\\\midrule
Sign & Informed fixed & $0.6141\;(0.0009)$ & -- & -- \\
 & Dyadic, forced & $0.6115\;(0.0009)$ & $0.6676\;(0.0644)$ & 2.763 \\
 & Dyadic, minimal & $0.6117\;(0.0009)$ & $0.6184\;(0.0640)$ & 1.058 \\
 & Polynomial, minimal & $0.6118\;(0.0009)$ & $0.5922\;(0.0593)$ & 1.104 \\
\addlinespace
OU & Informed fixed & $0.4660\;(0.0008)$ & -- & -- \\
 & Dyadic, forced & $0.4644\;(0.0008)$ & $0.4116\;(0.0724)$ & 2.702 \\
 & Dyadic, minimal & $0.4646\;(0.0008)$ & $0.3495\;(0.0716)$ & 1.024 \\
 & Polynomial, minimal & $0.4645\;(0.0008)$ & $0.3850\;(0.0729)$ & 1.015 \\
\bottomrule\end{tabular}\end{table}

Minimal resets reduce update turnover in both models (Table~\ref{tab:simulation}). The polynomial uninformed trader has a smaller mean gap than the dyadic minimal-reset uninformed trader under sign drift, but a larger one under OU. Finite-horizon rankings need not follow the asymptotic constants.

Terminal estimator MSEs are 0.003646 for sign drift and 0.008369 for OU, against asymptotic benchmarks $1/256$ and $2/256$. The sign Euler score is mechanically Gaussian on its generation grid, so this is an implementation check rather than a local-time discretization test; see~\cite{mazzonetto2024} for discrete inference.

\begin{figure}[htbp]\centering
\begin{tikzpicture}
\begin{semilogxaxis}[width=.91\linewidth,height=6.6cm,xlabel={Variance horizon $U$},ylabel={Fixed-band minus uninformed trader net profit},xmin=3.5,xmax=280,xtick={4,16,64,256},xticklabels={4,16,64,256},legend style={font=\footnotesize,draw=none},legend pos=north west,tick label style={font=\small},label style={font=\small},grid=major]
\addplot[semithick,mark=*,error bars/y dir=both,error bars/y explicit] table[x=U,y=gap,y error=ci,row sep=\\] {U gap ci\\
4 0.4462816151 0.0406091149 \\
16 0.4720296733 0.0577012636 \\
64 0.5645263252 0.08283357353 \\
256 0.6183934997 0.1254757631 \\
};\addlegendentry{Sign: dyadic minimal}
\addplot[semithick,dashed,mark=square*,error bars/y dir=both,error bars/y explicit] table[x=U,y=gap,y error=ci,row sep=\\] {U gap ci\\
4 0.444858008 0.04149405306 \\
16 0.4700507448 0.05766682604 \\
64 0.565907444 0.0811583148 \\
256 0.5921760398 0.116290887 \\
};\addlegendentry{Sign: polynomial minimal}
\addplot[semithick,dotted,mark=triangle*,error bars/y dir=both,error bars/y explicit] table[x=U,y=gap,y error=ci,row sep=\\] {U gap ci\\
4 0.2773250898 0.04591026854 \\
16 0.2726366534 0.06447583568 \\
64 0.2646246296 0.09473175308 \\
256 0.3494872979 0.1402935053 \\
};\addlegendentry{OU: dyadic minimal}
\addplot[semithick,dashdotted,mark=diamond*,error bars/y dir=both,error bars/y explicit] table[x=U,y=gap,y error=ci,row sep=\\] {U gap ci\\
4 0.2881634332 0.0461445209 \\
16 0.2996189449 0.06587965937 \\
64 0.3045349399 0.101566179 \\
256 0.3850398515 0.1428001304 \\
};\addlegendentry{OU: polynomial minimal}
\end{semilogxaxis}\end{tikzpicture}
\caption{Sampled fixed-band profit minus the uninformed trader's profit, with pointwise 95\% Monte Carlo intervals. Within-model comparisons share paths; the two model samples are independent. These are policy gaps, not estimates of the informed optimum.}
\label{fig:new-gaps}\end{figure}
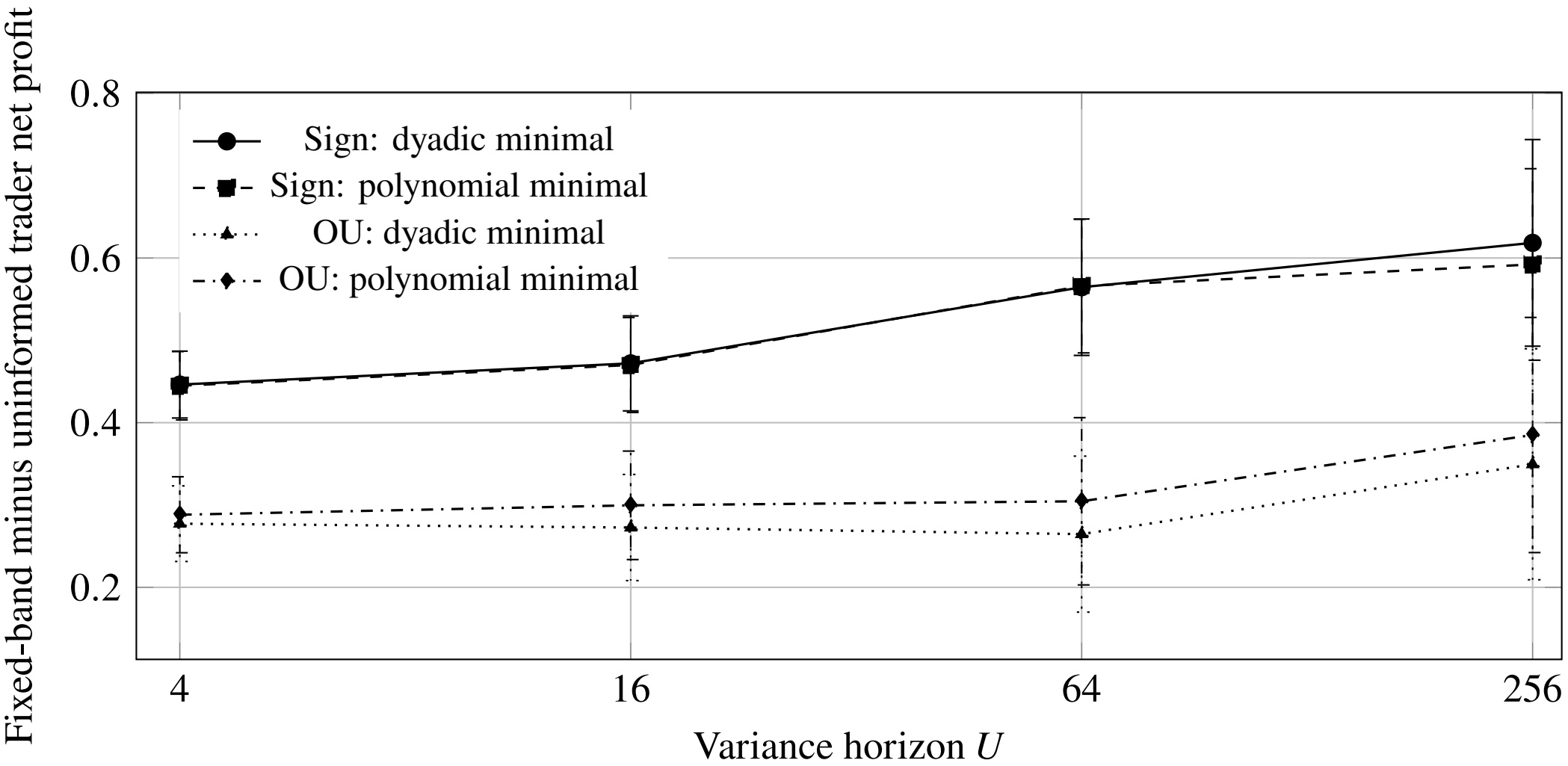

\subsection{Fixed-refresh comparison}
A separate experiment uses 1,024 independent paths per model with the same parameters, $\Delta=1/512$, and $U=256$. It adds an uninformed trader that refreshes at $1,2,3,\ldots$ with minimal resets: 255 parameter decisions before the horizon, each causing a trade only when required by the new band.

\begin{table}[htbp]\centering\small
\caption{Fixed-refresh experiment at $U=256$: paired grid-policy gaps, with Monte Carlo standard errors. Update units include entry.}
\label{tab:fixed-refresh}\renewcommand{\arraystretch}{1.15}
\begin{tabular}{@{}llrr@{}}\toprule
Model & Parameter-update rule & Fixed-band gap & Update units\\\midrule
Sign & Dyadic minimal & $0.7279\;(0.0876)$ & 1.062 \\
 & Fixed refresh, minimal & $0.6925\;(0.0809)$ & 2.416 \\
OU & Dyadic minimal & $0.3372\;(0.1015)$ & 1.018 \\
 & Fixed refresh, minimal & $0.2903\;(0.0940)$ & 1.549 \\
\bottomrule\end{tabular}\end{table}

Fixed refreshes improve mean profit over dyadic minimal resets by 0.0355 (paired standard error 0.0594) for sign drift and 0.0469 (0.0697) for OU. Neither difference resolves the finite-horizon ranking.

\subsection{An OU regret certificate for a grid policy}
Exact OU transitions give the joint law of the observed prices. A grid rule holding positions constant between observations is therefore an admissible continuous-model strategy, with gain equal to the observed-increment sum. Trapezoidal estimation and band interpolation are part of that rule. The Euler sign sample does not have this exact-law property.

For the OU grid uninformed trader $H^{\Delta}$, the deterministic value certificate therefore implies
\begin{equation}\label{eq:grid-regret-certificate}
\max\{0,\Cert_\theta(U)-3c-\E_\theta\Pi_U(H^{\Delta})\}
\le\Reg_\theta(U;H^{\Delta})
\le\Cert_\theta(U)-\E_\theta\Pi_U(H^{\Delta}).
\end{equation}
Here the informed comparator may trade continuously, while the specified uninformed trader trades on the grid.

Apply~\eqref{eq:exact-deficit-identity} to the flat position. With $v_t=(1-e^{-2\theta t})/(2\theta)$, the certificate becomes the one-dimensional integral
\begin{equation}\label{eq:OU-certificate-integral}
\Cert_\theta(U)=\int_0^U\theta\sqrt{\frac{2v_t}{\pi}}
 \exp\!\left(-\frac{(h_\theta^*)^2}{2v_t}\right)\dd t.
\end{equation}
The integrand is zero at $t=0$. The true parameter is used for evaluation, not supplied to the uninformed trader.

\begin{table}[htbp]\centering\footnotesize
\caption{Regret certificate for the fixed-refresh OU grid uninformed trader. Plug-in endpoints use the sample profit mean; outer endpoints add $1.96$ Monte Carlo standard errors. The plug-in interval is not a confidence interval.}
\label{tab:regret-certificate}\renewcommand{\arraystretch}{1.2}\setlength{\tabcolsep}{3.4pt}
\begin{tabular}{@{}rrrrr@{}}\toprule
$U$ & $\Cert_1(U)$ & Net-profit mean (SE) & Plug-in interval & MC outer interval\\\midrule
16 & 7.2903 & $6.8089\;(0.0739)$ & $[0.3314,\,0.4814]$ & $[0.1866,\,0.6262]$ \\
64 & 29.7575 & $29.4134\;(0.1474)$ & $[0.1941,\,0.3441]$ & $[0.0000,\,0.6331]$ \\
256 & 119.6263 & $119.3259\;(0.3022)$ & $[0.1504,\,0.3004]$ & $[0.0000,\,0.8927]$ \\
\bottomrule\end{tabular}\end{table}

The deterministic width $3c=0.15$ and Monte Carlo uncertainty are separate; the latter is larger at $U=256$. Outer intervals use pointwise normal approximations, without finite-sample coverage guarantees. Quadrature was cross-checked against the endpoint-potential representation.

\subsection{Reproducibility}
The source archive contains simulation code, seeds, path-level snapshots, quadrature results, and algebra and accounting checks. These include switch matching, reset compatibility, second-order corrector sensitivity, the deficit identity, and two evaluations of the OU certificate. Appendix~\ref{app:numerics} specifies the event order and software.

\section{Discussion}\label{sec:limitations}
The model separates learning from experimentation: prices are observed regardless of positions, and trades have no impact. In controlled-observation problems such as market making, both estimation risk and state stability can depend on the policy. Extending the result there requires new bounds for those terms. Within the passive setting, unknown centers, asymmetric drifts, jumps, and state-dependent costs are natural tests of the corrector construction.

The objective is expected net profit under a unit position cap, without funding, wealth, or drawdown constraints. Its regret bound does not control realized trading risk. The constants rely on positive transaction costs and mean reversion bounded away from zero. Fixed-refresh bounds also depend on the refresh interval; continuous parameter updating is not covered by taking that interval to zero.

Observation and execution discretization remain separate questions. The OU certificate evaluates a particular grid policy against the continuous-model optimum, but does not show convergence to a continuously executed uninformed trader. A joint treatment would have to control delayed boundary trades, estimated quadratic variation, local-time error, and microstructure noise. Likewise, the leading constants are policy-specific. A minimax lower bound would require relating statistical indistinguishability to unavoidable execution deficits.

\section{Conclusion}
Updating an estimate need not require changing a position. Reset-compatible correctors make that distinction quantitative: they combine inventory values and paid costs before summing across updates. Stationarity at the informed band adds a second-order bound, allowing fixed-interval parameter refreshes with logarithmic regret in the sign-drift and OU models.

The deficit identity supplies the other half of the argument. It compares the uninformed trader with the informed finite-horizon optimum over all capped finite-variation positions, rather than only with a fixed band, and gives a computable certificate of width at most $3c$. Together, these results connect statistical error to trading performance while retaining the costs of execution.

\bigskip
\appendix
\section{Uniform diffusion estimates and the integral corrector:
proof of Theorem 4.2}\label{app:analytic}
\subsection{Tail control and moments}
Let $\phi(x)=\exp(a\sqrt{1+x^2})$ with $0<a<2\beta_0$. Direct differentiation gives
\begin{equation}\label{eq:lyapunov-ratio}
\frac{\mathcal A_\theta\phi(x)}{\phi(x)}
=\frac{a b_\theta(x)x}{\sqrt{1+x^2}}
 +\frac{a}{2(1+x^2)^{3/2}}
 +\frac{a^2x^2}{2(1+x^2)}.
\end{equation}
Oddness and~\eqref{eq:drift-bounds} make the limiting upper bound outside large compact sets at most $-a\beta_0+a^2/2<0$, uniformly in $\theta$. On compact sets the ratio is bounded uniformly. Thus there are $C,\lambda>0$ such that
\begin{equation}\label{eq:lyapunov}
\mathcal A_\theta\phi\le C-\lambda\phi.
\end{equation}
Apply It\^o's formula stopped on compact spatial intervals and then use Fatou's lemma and the usual integrating-factor argument. Nonexplosion and the linear growth of the drift justify localization, yielding
\begin{equation}\label{eq:exp-moments}
\E_{\theta,x}\phi(Y_u)\le e^{-\lambda u}\phi(x)+C/\lambda.
\end{equation}
This proves~\eqref{eq:uniform-moment} from $x=0$. It also proves bounded-in-time moments from each fixed starting state, although the bound in~\eqref{eq:exp-moments} is not asserted to grow only linearly in that state. On a fixed finite interval, linear drift growth and Brownian moment bounds give integrable state suprema of all finite orders.

The tail condition implies $w_\theta(x)\le C e^{-2\beta_0|x|}$ outside a uniform compact interval. The constants can be chosen uniformly because the drift is locally uniformly bounded. Consequently $0<\inf_\theta\Znorm_\theta\le\sup_\theta\Znorm_\theta<\infty$, and $w_\theta/\Znorm_\theta$ is the invariant probability density. Its identification follows by the zero-current equation $(w_\theta)'=2b_\theta w_\theta$ and the natural boundaries. These are the standard one-dimensional diffusion conventions used in~\cite{karatzas1991}.

For $x\le-r_0$, oddness gives $b_\theta(x)\ge\beta_0$. Hence, for $z\le x$,
\[
\frac{w_\theta(z)}{w_\theta(x)}
=\exp\left(-2\int_z^xb_\theta(y)\dd y\right)
\le e^{-2\beta_0(x-z)}.
\]
It follows that $D_\theta(x)\le1/\beta_0$ on this negative tail. On any fixed compact interval, the numerator and reciprocal denominator in~\eqref{eq:DI} are uniformly bounded. Therefore, for every finite $H$,
\begin{equation}\label{eq:DI-bounds}
\sup_{\theta,x\le H}|D_\theta(x)|<\infty,
\qquad |I_\theta(x)|\le C_H(1+|x|)\quad(x\le H).
\end{equation}
These are the specific bounds required by the corrector; no uniformly bounded corrector on the entire real line is assumed.

\subsection{Proof of the frozen identity in Theorem~\ref{thm:diffusion-corrector}}
The function $D_\theta$ is continuous across zero and locally absolutely continuous. Away from zero,
\[
D_\theta'=2-2b_\theta D_\theta,
\qquad I_\theta'=D_\theta.
\]
For $f(x)=R I_\theta(x)-x$, direct calculation gives
\begin{equation}\label{eq:f-poisson}
\frac12f''+b_\theta f'+b_\theta
=\frac R2(D_\theta'+2b_\theta D_\theta)=R.
\end{equation}
By oddness, $V(x,q)=f(qx)$ satisfies $\mathcal A_\theta V+q b_\theta=R$ in either continuation region. The continuity of $f'$ at zero means no zero-level local-time term appears in generalized It\^o's formula.

Evenness of $w_\theta$ implies~\eqref{eq:D-symmetry}. Integrating that identity yields
\begin{equation}\label{eq:I-difference}
I_\theta(h)-I_\theta(-h)=2\Znorm_\theta J_\theta(h).
\end{equation}
At a reversal the signed state changes from $h$ to $-h$. With $R$ given by~\eqref{eq:general-rate},
\begin{equation}\label{eq:switch-match-proof}
f(-h)-f(h)=2h-2R\Znorm_\theta J_\theta(h)=2c.
\end{equation}
Apply generalized It\^o's formula between switches, add the jumps in~\eqref{eq:switch-match-proof}, and combine with the gain integral. If $N_s^h$ denotes the number of internal reversals, then
\begin{align}
J_s^h&:=\int_0^sH_{u-}\dd Y_u-2cN_s^h\nonumber\\
&=sR+V_{\theta,h}(x,q)-V_{\theta,h}(Y_s,H_s)
 +\int_0^s[H_{u-}+\partial_xV_{\theta,h}(Y_u,H_{u-})]\dd B_u.
\label{eq:full-frozen-proof}
\end{align}
The integrand is uniformly bounded on $\Theta\times\mathcal H$ by~\eqref{eq:DI-bounds}, so the last integral is square integrable. Its conditional mean is zero on a block whose parameter and initial inventory are chosen from the entry information; uniform bounds also apply to these measurable random parameters.

For completeness, a continuous path on a finite time interval is uniformly continuous, whereas successive hysteresis reversals require alternating moves of size $2h>0$. The number of reversals is therefore finite pathwise. To justify expectations, first stop at the $n$th reversal and a bounded spatial exit. Remove the spatial and switching localizations. The martingales converge in $L^2$ by the bounded-integrand estimate; the corrector endpoints converge in $L^1$ by linear growth and finite-horizon state-supremum bounds. Formula~\eqref{eq:full-frozen-proof} then implies integrability of $2cN_s^h$, since all other terms are integrable. This establishes the integrability of costs rather than assuming it from pathwise finiteness.

Adding entry and liquidation costs and taking expectations proves~\eqref{eq:fixed-finite}. With a fixed initial state,~\eqref{eq:exp-moments} bounds the terminal first moment uniformly in $s$. Division by $s$ proves the long-run rate~\eqref{eq:general-rate}.

\subsection{Unique optimal band and parameter sensitivity}
Write $J=J_\theta$. Since $b_\theta(h)<0$ for $h>0$,
\[
J'(h)=w_\theta(h)^{-1}>0,\qquad
J''(h)=-2b_\theta(h)w_\theta(h)^{-1}>0.
\]
The sign of $\partial_hR_\theta$ is the sign of
$F_\theta(h)=J(h)-(h-c)J'(h)$.
We have $F_\theta(c)>0$ and
\begin{equation}\label{eq:F-derivative}
F_\theta'(h)=-(h-c)J''(h)<0\quad(h>c).
\end{equation}
Moreover,
\[
\frac{J(h)}{J'(h)}=\int_0^h\frac{w_\theta(h)}{w_\theta(z)}\dd z
\le C e^{-2\beta_0(h-r_0)}+(2\beta_0)^{-1}
\]
for $h\ge r_0$. Thus $F_\theta(h)<0$ for large $h$, uniformly on $\Theta$. Its unique root is the unique maximizer. The stationary-density formula~\eqref{eq:optimal-density} follows by substitution.

The parameter regularity in Assumption~\ref{ass:diffusion} permits differentiation under the defining integrals. Together with the local spatial regularity away from zero, it makes $F_\theta(h)$ twice continuously differentiable near each root. Equation~\eqref{eq:F-derivative} is nonzero there, so the implicit-function theorem gives a $C^2$ optimal-band map. Compactness gives a common interval $\mathcal H\Subset(c,\infty)$, a bound $L_h$ on its derivative, and a bound $C_R$ on $|\partial_{hh}R_\theta(h;c)|$ for $h\in\mathcal H$. Taylor's theorem then yields
\[
0\le R_\theta^*-R_\theta(h_\eta^*;c)
\le\tfrac12 C_R|h_\eta^*-h_\theta^*|^2
\le\tfrac12 C_RL_h^2\|\eta-\theta\|^2.
\]
This completes the proof of Theorem~\ref{thm:diffusion-corrector}.

To obtain~\eqref{eq:small-cost-general}, expand
$w_\theta(x)^{-1}=1+2a_\theta x^{\beta+1}/(\beta+1)+o(x^{\beta+1})$.
The optimality equation is equivalently $c=h-J(h)/J'(h)$, whose right-hand side is
$2a_\theta h^{\beta+2}/(\beta+2)+o(h^{\beta+2})$.
The unique root tends to zero as $c\downarrow0$, since strict convexity gives $J(h)<hJ'(h)$ for every $h>0$ when $c=0$. This proves the stated scale.

\section{Verification for all capped finite-variation positions:
proof of Theorem 4.6}\label{app:verification}
Fix $\theta$, write $h=h_\theta^*$ and $R=R_\theta^*$, and set $\overline V_q=\overline V_{\theta,h}(\cdot,q)$. The proof establishes the identity and the explicit certificate in Theorem~\ref{thm:global}, not only an upper verification inequality.

\subsection{Regularity and the inventory gradient}
At $x=h$, the left derivative of the long-position potential is $RD_\theta(h)-1$, and the right derivative of its extension is $-RD_\theta(-h)+1$. They agree because
\[
R[D_\theta(h)+D_\theta(-h)]
=\frac{w_\theta(h)}{\Znorm_\theta}\frac{2\Znorm_\theta}{w_\theta(h)}=2.
\]
The same argument applies at $-h$. The potentials are $C^1$, with locally absolutely continuous derivatives, bounded first derivatives, and at most linear growth. The drift may jump at zero, but the first derivatives of the potentials do not. Their second derivatives can be used almost everywhere in generalized It\^o's formula; no interface local-time term remains.

For $|x|\le h$, put $d_\theta(x)=\overline V_-(x)-\overline V_+(x)$. Then
\begin{equation}\label{eq:obstacle-difference}
d_\theta(x)=2x-2R\Znorm_\theta\int_0^xw_\theta(z)^{-1}\dd z,
\quad d_\theta'(x)=2\left(1-\frac{w_\theta(h)}{w_\theta(x)}\right)\ge0.
\end{equation}
The endpoint values are $d_\theta(h)=2c$ and $d_\theta(-h)=-2c$. Outside this interval, the extensions saturate at $2c$ and $-2c$, respectively. Hence $z_\theta=-d_\theta/2$ satisfies $|z_\theta|\le c$, with $z_\theta(h)=-c$ and $z_\theta(-h)=c$.

\subsection{The exact generator deficit}
For mode $q$, the equation $\mathcal A_\theta\overline V_q+q b_\theta=R$ holds in its continuation region. If $qx>h$, the extension is the opposite mode's potential minus $2c$, so
\[
\mathcal A_\theta\overline V_q(x)+q b_\theta(x)=R+2q b_\theta(x).
\]
On this region $q b_\theta(x)<0$. Affine interpolation in $a\in[-1,1]$ therefore gives exactly
\[
R-[\mathcal A_\theta\mathcal V_\theta(x,a)+a b_\theta(x)]
=|b_\theta(x)|(1+a\sgn x)\ind_{\{|x|>h\}}=\ell_\theta(x,a).
\]
The identity is needed only almost everywhere. A nondegenerate diffusion spends zero Lebesgue time at $0$ and at the two fixed boundaries, so their assigned generator values are immaterial.

\subsection{Continuous inventory changes, jumps, and integrability}
For $U>0$, include the initial atom by $H_{0-}=0$, and set $H_U=0$ after the last gain. Let $\mathrm dH^+$ and $\mathrm dH^-$ be the positive and negative variation measures of this extended path. Thus
\[
\mathrm dH=\mathrm dH^+-\mathrm dH^-,\qquad
\mathrm d\TV(H)=\mathrm dH^++\mathrm dH^-.
\]
The notation refers to variation of inventory, not the differential of its absolute value. Between and at trading times, generalized It\^o's formula gives
\begin{align}
\mathrm d(\Pi+\mathcal V_\theta(Y,H))
={}&[R-\ell_\theta(Y,H_{-})]\dd u
 +[H_{-}+\partial_x\mathcal V_\theta(Y,H_{-})]\dd B_u\nonumber\\
&-(c-z_\theta(Y_u))\,\mathrm dH_u^+
 -(c+z_\theta(Y_u))\,\mathrm dH_u^-.
\label{eq:FV-verification}
\end{align}
There is no continuous quadratic covariation with $H$. At an inventory jump, the change of $\mathcal V$ is exactly $z_\theta(Y_u)\Delta H_u$, because the potential is affine in inventory and the price is continuous. Thus no higher-order jump remainder has been omitted.

The Brownian integrand is uniformly bounded, so its integral on a finite horizon is a square-integrable true martingale. The running deficit is at most $2B(1+|Y_u|)$ and has finite expectation by the state-moment bound. The trading deficit is at most $2c\TV_U(H)$ and is integrable by admissibility. Endpoint potentials are integrable by linear growth. These bounds justify taking expectations after localization, independently of the number of jumps of $H$. Integrating~\eqref{eq:FV-verification} and using the zero initial and terminal inventory proves~\eqref{eq:exact-deficit-identity}.

\subsection{The \texorpdfstring{$3c$}{3c} certificate and the benchmark bridge}
For the informed band, the active position is always in its continuation region except at switching instants; hence the running deficit is zero. A sale of two units at $+h$ has deficit $2(c+z_\theta(h))=0$, and a purchase of two units at $-h$ has deficit $2(c-z_\theta(-h))=0$. All internal trading deficits therefore vanish. The entry at $Y_0=0$ costs $c$ and $z_\theta(0)=0$. If $q_{U-}\in\{-1,1\}$ is the position before liquidation, its exit deficit is $c+q_{U-}z_\theta(Y_U)\in[0,2c]$. Consequently, pathwise,
\begin{equation}\label{eq:band-deficit}
\Defect_\theta(U;H^{\rm band})=2c+q_{U-}z_\theta(Y_U)\in[c,3c].
\end{equation}
The upper value bound follows from nonnegativity of every deficit; the informed band gives the lower bound. The zero strategy gives the additional lower bound zero. Taking the infimum of expected deficits proves~\eqref{eq:regret-deficit}--\eqref{eq:regret-certificate}, without requiring existence of a finite-horizon optimizer.

Finally, $|\Cert_\theta(U)-UR_\theta^*|$ is uniformly bounded by the state-moment and corrector-growth estimates. Together with~\eqref{eq:three-c-certificate}, this proves~\eqref{eq:value-O1}. At $U=0$ the value and the uninformed trader's profit are both zero. The constant $3c$ is not claimed to be the smallest possible certificate width; it is an explicit uniform bound obtained without solving a finite-horizon free-boundary problem.

\section{OU risk, the central limit theorem, and constants:
proof of Proposition 5.2}\label{app:ou}
For the zero-start process in~\eqref{eq:ou-model},
\begin{equation}\label{eq:OU-cov}
v(s):=\E_\theta Y_s^2=\frac{1-e^{-2\theta s}}{2\theta},\qquad
\operatorname{Cov}(Y_s,Y_t)=v(s)e^{-\theta(t-s)},\quad s\le t.
\end{equation}
Consequently
\[
\E_\theta A_u=\frac1{2\theta}-\frac{1-e^{-2\theta u}}{4\theta^2u}.
\]
For centered jointly Gaussian random variables,
$\operatorname{Cov}(Y_s^2,Y_t^2)=2\operatorname{Cov}(Y_s,Y_t)^2$.
It follows that
\begin{align}
\operatorname{Var}_\theta(A_u)
&=\frac4{u^2}\int_0^u\int_s^u v(s)^2e^{-2\theta(t-s)}\dd t\dd s\nonumber\\
&\le\frac1{\theta^2u^2}\int_0^u\int_s^u e^{-2\theta(t-s)}\dd t\dd s
\le\frac1{2\theta^3u}.
\label{eq:OU-var}
\end{align}
The squared bias is at most $1/(16\theta^4u^2)$. Since $1/(2\theta)\in[a_-,a_+]$, projection cannot increase the distance to this value. The reciprocal map $a\mapsto1/(2a)$ is Lipschitz with constant $2\hi^2$ on that interval. Combining these facts proves~\eqref{eq:ou-risk}.

It\^o's formula for $Y_u^2$ gives, with $M_u=\int_0^uY_s\dd B_s$,
\begin{equation}\label{eq:OU-martingale}
A_u-\frac1{2\theta}=\frac{2M_u-Y_u^2}{2\theta u}.
\end{equation}
Equation~\eqref{eq:OU-var} and the bias bound show $[M]_u/u=A_u\to1/(2\theta)$ in probability. The continuous-martingale central limit theorem yields $M_u/\sqrt u\Rightarrow N(0,1/(2\theta))$, while $Y_u^2/\sqrt u\to0$ in probability by Gaussian moment bounds. Thus
\[
\sqrt u(A_u-1/(2\theta))\Rightarrow N(0,1/(2\theta^3)).
\]
At an interior parameter projection is inactive with probability tending to one, and the delta method gives variance $(2\theta^2)^2/(2\theta^3)=2\theta$ for~\eqref{eq:ou-clt}.

For uniform integrability, the Burkholder--Davis--Gundy inequality and uniform fourth moments of $Y$ imply
\[
\E M_u^4\le C\E\left(\int_0^uY_s^2\dd s\right)^2\le C u^2.
\]
Uniform eighth moments of $Y_u$ and~\eqref{eq:OU-martingale} give
$u^2\E|A_u-1/(2\theta)|^4\le C$ for $u\ge u_0$. Apply the same projection and reciprocal Lipschitz bounds to obtain
$\sup_{u\ge u_0}u^2\E|\widehat\theta(u)-\theta|^4<\infty$.
This proves the uniform integrability used in Theorem~\ref{thm:sharp}. At an endpoint the limiting reciprocal-projection error is one-sided; its squared normal moment is halved.

Finally, differentiating~\eqref{eq:ou-band} yields the stated $\partial_\theta h_\theta^*$. One convenient identity is
\[
\partial_\theta J_\theta(h)=\int_0^h z^2e^{\theta z^2}\dd z
=\frac{h e^{\theta h^2}-J_\theta(h)}{2\theta}.
\]
At the optimum, $(\log R_\theta)_{hh}=-J_\theta''/J_\theta=-2\theta h/(h-c)$, which gives~\eqref{eq:ou-derivatives}. Inserting the asymptotic variance $2\theta$ into the Hessian formula for $\kappa$ proves~\eqref{eq:ou-kappa}.

\section{Stopping at a deterministic calendar horizon:
proof of Proposition 6.1}\label{app:calendar}
Let $\sigma=Q_T$ and $\overline U=\overline v^2T$. Because the clock is continuous and strictly increasing,
$\{Q_T\le u\}=\{T\le\tau_u\}\in\mathcal F_{\tau_u}$, so $\sigma$ is a stopping time in the variance-time filtration and $\sigma\le\overline U$. Brownian martingales with uniformly bounded integrands can therefore be stopped at $\sigma$ without changing their mean.

The terminal state must be treated separately. Let $\tau_R=\inf\{u:|Y_u|\ge R\}$. The weaker consequence $\mathcal A_\theta\phi\le C$ of~\eqref{eq:lyapunov}, stopped at $\tau_R\wedge s$, yields
\[
\Pp_\theta\!\left(\sup_{u\le s}|Y_u|\ge R\right)
\le \min\{1,\ C'(1+s)e^{-aR}\}.
\]
Spatial localization and Fatou's lemma justify this bound for the unbounded Lyapunov function. Integrating the tail gives
\begin{equation}\label{eq:maximum-bound}
\sup_{\theta\in\Theta}\E_\theta\sup_{u\le s}|Y_u|
\le C''[1+\log(1+s)].
\end{equation}
Thus a linear-growth corrector at $Y_\sigma$ has expected absolute value of this order, even though its value at deterministic times has a uniform first moment.

On $\{\sigma\le u_0\}$ the uninformed trader is flat. On its complement, stop the pathwise telescoping identity~\eqref{eq:pathwise-telescope} at $\sigma$. The final endpoint is controlled by~\eqref{eq:maximum-bound}. At each deterministic epoch, the indicator $\{\sigma>u_k\}$ is measurable at entry, and the stopped block martingale has mean zero. The expected absolute sum of parameter-change terms is bounded by
\[
L_V\sum_{\substack{k\ge1\\u_k<\overline U}}\E_\theta[(1+|Y_{u_k}|)
 \|\widehat\theta_k-\widehat\theta_{k-1}\|],
\]
which is uniformly bounded by the geometric-epoch variation estimate. No independence of $\sigma$, the estimate, and the entry state is needed.

Since $\Loss_\theta\ge0$, the statistical loss accrued before the random terminal time is bounded above, pathwise, by the sum over the corresponding full deterministic blocks up to $\overline U$. Taking expectations gives
\[
\E_\theta\int_{u_0}^{\sigma}\Loss_\theta(\widehat\theta_{k(u)})\dd u
\le L\sum_{u_k<\overline U}(u_{k+1}-u_k)
 \E_\theta\|\widehat\theta_k-\theta\|^2
\le C[1+\log(1+T)],
\]
where the left integral is understood as zero for $\sigma\le u_0$. Initial observation loses at most $\overline R u_0$, and entry and liquidation remain bounded. These estimates prove~\eqref{eq:calendar-gap}. The drift term of the informed comparison is $R_\theta^*\E\sigma$, not $TR_\theta^*$.

For the full-information calendar benchmark, time-change any capped finite-variation calendar strategy to variance time and apply~\eqref{eq:FV-verification} up to $\sigma$. Its upper bound differs from $R_\theta^*\E\sigma$ by at most the endpoint estimate~\eqref{eq:maximum-bound}. Operating the informed fixed band until $\sigma$ gives the matching lower bound by the stopped frozen identity. This proves the remaining statements of Proposition~\ref{prop:calendar}. The endpoint estimate is logarithmic here, so the argument does not identify a calendar-time leading constant.

\section{Numerical event order and reproducibility: Section 7}\label{app:numerics}
At grid time $u_n$, a policy observes the current price and the statistic computed from completed increments. If $u_n$ is an epoch, it updates the estimate and band and applies its reset rule. Otherwise it applies the ordinary boundary rule. It then pays $c$ times the absolute position change. Only after this decision is the next independent innovation drawn. The holding earns the next observed price increment, and the score or occupation integral is updated. At a reporting horizon, a hypothetical liquidation is deducted from the stored profit but does not change the state used to continue the longer-horizon path. Updates exactly at the reporting horizon are not charged to the already completed horizon.

The sign recursion is
\[
Y_{n+1}=Y_n-\theta\sgn_+(Y_n)\Delta+\sqrt\Delta\,\xi_{n+1},
\qquad
Z_{n+1}=Z_n-\sgn_+(Y_n)(Y_{n+1}-Y_n),
\]
with $\sgn_+(0)=1$. The OU recursion is
\[
Y_{n+1}=e^{-\theta\Delta}Y_n+
\sqrt{\frac{1-e^{-2\theta\Delta}}{2\theta}}\,\xi_{n+1},
\]
and its occupation integral is incremented by
$\Delta(Y_n^2+Y_{n+1}^2)/2$.
The uninformed trader's estimates are computed only from its observed path. True parameters appear in the data generator, the informed comparator, and separately recorded diagnostic rate losses; they are not used in uninformed trader decisions.

Optimal-band roots are calculated on a grid of 4,097 possible parameter values in $[0.5,2]$, followed by linear interpolation in simulation. The analytic routines use a bracketed root solver; the identity checks compare derivatives with independent finite differences. The interpolation is an additional numerical approximation, distinct from the mathematical policy analyzed in the theorems. It is not fitted to trading outcomes.

Path seeds are $530913+j$ for the sign model and $630913+j$ for OU, where $j=0,\ldots,2047$. The reported run used Python 3.13.5, NumPy 2.3.5, SciPy 1.17.0, and Numba 0.65.1. Monte Carlo standard errors are sample standard deviations divided by $\sqrt{2048}$; paired standard errors use pathwise differences. The supplied scripts save the net and gross profits, total and update turnover, diagnostic statistical losses, and estimator snapshots. The archive also records the quadrature values and all numerical identity checks.

The added fixed-refresh runs use 1,024 paths per model, with seed bases 730914 (sign) and 830914 (OU), plus the path index. They use the same event order and generation scheme, with an extra parameter update every unit of variance time. All original comparisons remain available in their original data files. The new files are prefixed \texttt{v07\_}; \texttt{simulate\_fixed\_cadence.py} generates them, and \texttt{write\_audit\_numerics.py} forms the added tables. The OU value certificate is cross-checked by integrating the terminal potential against the Gaussian marginal law. Exact OU observation transitions eliminate state-transition bias at the grid points, but do not establish an observation-mesh error rate for the continuously executed uninformed trader.

\end{document}